\documentclass[twocolumn]{aastex701}
\usepackage{amsmath}
\usepackage{multirow}
\usepackage{xcolor}
\usepackage{rotating}
\usepackage{booktabs}

\newcommand{\centerhrulefill}{\leavevmode\leaders\vrule height 0.6ex depth -0.5ex\hfill\kern0pt}

\defcitealias{2025Siebert}{S26}

\begin{document}

\title{A Higher Precision Distance to a $z>2$ Type~Ia Supernova via\\ Twins Embedding Spectrophotometric Standardization}

\author[orcid=0009-0008-6389-9398]{Anousha Greiveldinger}
\affiliation{Department of Physics, University of California, Berkeley, CA 94720, USA}
\affiliation{E.O. Lawrence Berkeley National Laboratory, 1 Cyclotron Rd., Berkeley, CA, 94720, USA}
\email{anousha@berkeley.edu}

\author{Greg Aldering}
\affiliation{E.O. Lawrence Berkeley National Laboratory, 1 Cyclotron Rd., Berkeley, CA, 94720, USA}
\email{galdering@lbl.gov}

\author{Taylor J Hoyt}
\affiliation{Department of Physics, University of California, Berkeley, CA 94720, USA}
\affiliation{E.O. Lawrence Berkeley National Laboratory, 1 Cyclotron Rd., Berkeley, CA, 94720, USA}
\email{thoyt@lbl.gov}

\author{Xiaosheng Huang}
\affiliation{Department of Physics \& Engineering Physics, Santa Clara University, 500 El Camino Real, Santa Clara, CA, 95053, USA}
\email{xhuang17@scu.edu}
\affiliation{E.O. Lawrence Berkeley National Laboratory, 1 Cyclotron Rd., Berkeley, CA, 94720, USA}

\author{Saul Perlmutter}
\affiliation{Department of Physics, University of California, Berkeley, CA 94720, USA}
\affiliation{E.O. Lawrence Berkeley National Laboratory, 1 Cyclotron Rd., Berkeley, CA, 94720, USA}
\email{saul@lbl.gov}

\author[orcid=0009-0004-8106-9452]{Jannik Truong}
\affiliation{Department of Physics, University of California, Berkeley, CA 94720, USA}
\affiliation{E.O. Lawrence Berkeley National Laboratory, 1 Cyclotron Rd., Berkeley, CA, 94720, USA}
\email{jannik@berkeley.edu}

\begin{abstract}
Type~Ia supernova (SN~Ia) constraints on the universe's expansion are based on the assumption that their standardized luminosities do not systematically evolve with redshift, which requires that demographic evolution is accounted for in current standardization models. At $z>1$, it remains unclear how well distant SNe~Ia resemble those nearby. In this work, we present the application of Twins Embedding --- an empirical spectrophotometric standardization model trained on nearby SNe~Ia --- to SN\,2025ogs, which was observed with NIRSpec on the \textit{James Webb Space Telescope}. At $z=2.09$, this is the first use of Twins Embedding at high-$z$. From a single spectrum, we find that SN\,2025ogs shows excellent agreement with the nearby SN~Ia model. In our \textit{baseline} analysis we find a differential distance modulus $\Delta \mu_{0.05}^{2.087} = 9.24\pm0.13 (\text{stat}) \pm 0.01 (\text{sys})$, providing $\sim1.9\times$ more statistical weight than the light curve standardization of SN\,2025ogs. Using a reference $\mu_{\text{ref}}(z=0.05)$ from SNe+BAO+CMB $w_0w_a$ cosmological parameters, this translates to a total distance modulus $\mu = 46.08\pm 0.13$(stat)$\pm0.01$(sys). The higher precision of spectrophotometric SN~Ia distances and their reduced dependence on host galaxy properties will significantly enhance the cosmological constraints achievable with the next stage of space-based telescopes. \textit{JWST} is already capable of obtaining spectra of SNe\,Ia to even higher redshifts, and the \textit{Nancy Grace Roman Space Telescope} and \textit{Lazuli Space Observatory} will contribute large numbers of SN~Ia spectra at high redshifts.

\end{abstract}

\section{Introduction} 

Type~Ia supernovae (SNe~Ia) are one of the strongest cosmological probes because they are very luminous standardizable candles ($L\sim L_*$). Distance measurements to SNe~Ia led to the discovery of the accelerated expansion of the universe \citep{1998Riess,1999Perlmutter}. Peak brightnesses in the $B$~band have an unstandardized dispersion of $\sim$0.4~mag; SNe~Ia must be standardized before they are used for cosmology. 

Correlations between light curve parameters and luminosity \citep{1993Phillips,1996Riess,1998Tripp} reduce the dispersion to $\sim$0.15~mag, equivalent to a distance uncertainty of $\sim7\%$. There are several commonly used standardization methods that rely on photometry alone, returning color or dust extinction and light curve shape parameters: \texttt{SALT2} \citep{2007Guy}, \texttt{SNooPy} \citep{2011Burns}, \texttt{BayeSN} \citep{Mandel22,Grayling24}, and \texttt{SNEMO} \citep{2018Saunders}. Their Hubble residual RMS on their respective samples are 0.16~mag (\texttt{SALT2}), 0.10~mag (\texttt{BayeSN}, with NIR data), and 0.14~mag (\texttt{SNEMO7}, \citealt{2020Rose}), while \texttt{SNooPy} yields an intrinsic dispersion of 0.15~mag in the $B$~band \citep{2018Burns,2023Uddin}. 

SN spectra contain additional information beyond that of a light curve, and can also be used to standardize SNe~Ia \citep{1995Nugent,Bailey09,2011Nordin}. 
\texttt{SUGAR} \citep{2020Leget} requires a spectrum near maximum light, while \texttt{SNEMO} can also use spectrophotometry for standardization. All fitters mentioned so far describe SNe~Ia using parameters that affect their luminosity corrections linearly.

\cite{2015Fakhouri} empirically standardized SNe by inferring the relative luminosity of a new SN from those of discrete spectrophotometrically similar ``twin'' SNe, drawing from a large sample that spanned a range of diverse SNe~Ia which have full spectral time series. This method of standardization resulted in a dispersion of $0.072\pm0.010$~mag for the sample used in \cite{2015Fakhouri}. Remarkably, single spectra taken at maximum light were found to standardize as accurately as using a full spectral time series \citep{2015Fakhouri}. \cite{2021BooneI} further explored the concept of spectrophotometric twins, finding that a \textit{nonlinear} three-dimensional continuous parameter space, called the Twins Embedding (TE), could describe the diversity of SN~Ia spectrophotometry acquired within 5~days of peak brightness. This model eliminates the need for a discrete twin. The TE method also identifies and successfully standardizes peculiar SNe often poorly fit by light curve models and rejected from many datasets \citep{2021BooneII}. The remaining unexplained dispersion after TE standardization was found to be $0.073\pm0.008$~mag. \cite{2022Stein} trained a Probabilistic Autoencoder (PAE) for SN~Ia standardization, also utilizing a nonlinear three-dimensional latent space, but taking a full spectral time series as the input instead. While advantageous for application to noisy spectral time series, Twins Embedding and PAE perform equally well when a high-SNR near-peak spectrum is available.

Existing linear standardization methods are known to be incomplete because even after standardization, SN Hubble residuals remain correlated with host galaxy properties. This was first discovered as a host galaxy ``mass step'' \citep{2010Sullivan,2010Kelly}. \cite{2021BooneII} show that standardizing with the nonlinear TE results in a negligible host mass step compared to standardizing with \texttt{SALT2} on the same data ($0.040\pm0.020$~mag versus $0.092\pm0.024$~mag).

The significant reduction of the mass step, which is now consistent with zero, and the significantly smaller unexplained dispersion from the Twins Embedding using rest-frame optical data alone suggests a more complete standardization, which is essential to making precision measurements of cosmological parameters with SNe~Ia. This may arise in part because the TE method employs a nonlinear three-dimensional manifold, a curved surface in spectral space across which the way the spectral features vary is based on location, unlike \texttt{SALT2}, \texttt{SNooPy}, \texttt{BayeSN}, etc., which model intrinsic SN~Ia diversity as a linear expansion about a mean. The TE method's approach of deweighting spectral regions with high intrinsic diversity, such as absorption lines, when measuring dust extinction is another unique difference.

\cite{2019Perlmutter} emphasize the need to obtain better measurements of dust property evolution and SN~Ia spectral energy distributions for the upcoming generation of SN-based dark energy measurements. \cite{childress14,Rigault20} show that the light curve width (often referred to as stretch) is strongly correlated with the demographics of the stellar population surrounding the SN. Current measurements of $w$ suggest that dark energy may be evolving \citep{2025Rubin,2025Abdul,2026Popovic,2026Hoyt,2026Rubin}. It is imperative that the possibility of SN (and SN host) evolution contributing to this evidence be reduced as much as possible. If supernova intrinsic luminosities at high-$z$ differ from those of nearby supernovae, applying current standardization techniques to the high-$z$ sample could bias measurements of these cosmological parameters.

A limited sample of well-studied SNe~Ia with spectra exists in the high-$z$ range \citep{2004Riess, 2004Riess1, 2007Riess, 2021Hayden}.
\cite{Perlmutter98} showed via spectroscopy that SNe~Ia out to $z=0.83$ were like nearby SNe. \cite{Coil2000} showed peak brightness spectra of a SN~Ia at $z=1.2$ that did not appear different from nearby SNe and \cite{2013Rubin} spectroscopically confirmed a SN~Ia at $z=1.71$.

The \textit{James Webb Space Telescope (JWST)} currently provides an unprecedented opportunity to observe SNe at high redshift ($z>2$). Its near-infrared sensitivity \citep{2023Gardner} enables observations of high-$z$ SNe that cover the full restframe optical regime ($\sim$300-900nm). The Near-Infrared Camera (NIRCam) and the Near-Infrared Spectrograph (NIRSpec) have limiting magnitudes of $\sim30$~mag and $\sim26$~mag a 10~ks integrations \citep{2023Rieke,2022Jakobsen}, so they can reach SNe~Ia to $z\sim3$.

Indeed, this high-$z$ sample is already growing. \textit{JWST} has now discovered of order a hundred SNe with $z > 1$ from a variety of programs such as JADES \citep[GO~1180;][]{DeCoursey2025}, NEXUS \citep[GO~5105;][]{Shen2024, Zhuang2026}, COSMOS-Web \citep[GO~1727;][]{Casey2023, Fox2026} together with PRIMER \citep[GO~1837;][]{Dunlop2021}, PEARLS \citep[GO~1176;][]{Windhorst2023, Yan2023}, COSMOS-3D \citep[GO~5893;][]{Kakiichi2024}, and VENUS \citep[GO~6882;][]{Coulter2026}.  Some of these, in turn, have limited spectroscopic follow-up \citep[GO~6541;][]{2024Pierel, Siebert2024, Coulter2025} \citep[GO~6585;][]{Pierel2025} \cite[GO~5324;][]{2025Siebert} \citep[DD~4446;][]{Chen2024} \citep[GO~2345;][]{Dhawan2024} \citep[DD~2767;][]{Dhanasingham2026}. In particular, three are non-lensed SNe~Ia at $z>2$: SN\,2023adsy \citep{2024Pierel}, SN\,2023aeax \citep{2025Pierel}, and SN\,2025ogs \citep[hereafter S26]{2025Siebert}.

Of these, SN\,2025ogs is the only one with a spectrum near maximum light and location well separated from its host galaxy. To apply TE, the spectrum must fall within $\pm5$ rest frame days of peak brightness \citep{2021BooneI}, although the alternative PAE \citep{2022Stein} method can work with a much larger range of phases. SN\,2025ogs, like SN\,1997ac \citep{1997Walton}, has little contamination from its host galaxy, thus avoiding subtraction systematics, limiting the distortion of the SN pseudo-continuum shape and line depths. Due to these factors, SN\,2025ogs is an ideal candidate to compare with low-$z$ SNe~Ia via the Twins Embedding method. In this work, we will show that SN\,2025ogs is well described by the continuous TE parameter space that is based on SNe in the nearby universe.

\section{Data}
\setcounter{footnote}{0}
SN\,2025ogs was serendipitously observed in COSMOS-3D imaging \citep{2025Shuntov} at RA=10h00m27.840s and Dec=+02$^{\circ}$13'31.41''. It was spectroscopically typed and identified as a normal Type~Ia supernova at $z=2.05$ by \citetalias{2025Siebert}. We use the published NIRCam photometry (PID 5893, \citealt{Kakiichi2024}; PID 5324, \citetalias{2025Siebert}) and perform our own extraction of the NIRSpec data. The dates, filters, and $m_{\text{AB}}$ of the photometry are given in Table~1 of \citetalias{2025Siebert}. Spectroscopic follow-up \citepalias[PID 5324][]{2025Siebert} occurred on May 6, 2025 with a  4011.95~s exposure. The data were acquired in the JWST NIRSpec Fixed Slit Spectroscopy mode with the S200A1 slit using the prism and CLEAR filter \citep{2022Jakobsen,2022Birkmann,2023Rigby}. The slit has a width of 0.2", a length of 3.2", and an aperture position angle $\theta_{\text{ap}} = 246.81^{\circ}$ (see Fig.~1 in \citetalias{2025Siebert} for the slit overlaid on imaging).

\begin{figure}
  \centering
  \includegraphics[width=.96\columnwidth]{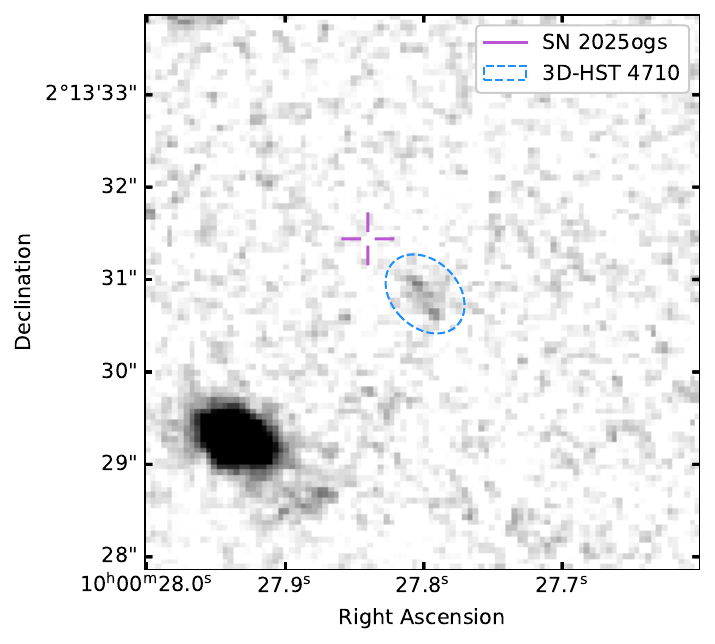}
  \caption{3D-HST F140W imaging \citep{2014Skelton} of the field including the location of SN\,2025ogs. The field is centered on the host galaxy (3D-HST ID 4710), indicated by the dashed blue ellipse. The location of SN\,2025ogs is marked on the image as a purple crosshair, though it was not visible at the time of these observations, which were taken between 2010 and 2012.}
  \label{fig:host_gal_loc}
\end{figure}

\subsection{SN\,2025ogs Spectroscopic Extraction}
The NIRSpec data were reduced to a spectral image using the default JWST Science Calibration Pipeline \citep{Bushouse26}. This performed background subtraction, applied dark, flat-field, gain, and wavelength- and position-dependent path-loss corrections. The spectrum was then flux calibrated, rectified, and resampled. To account for the cross-pixel correlation that occurs in the resampling of the spectrum, we assume that adjacent pixels are correlated with a constant correlation coefficient. For an extracted 1D spectrum, this covariance can be modeled using a tri-diagonal covariance matrix with the off-diagonal elements $a$ defined as
\begin{equation*}
    a_i = \rho \cdot \sigma_i \sigma_{i+1}
\end{equation*}
where $\sigma^2$ are the diagonal elements. For no resampling, we expect $\rho=0$, and for linear interpolation by $1/2$~pixel, we would expect $\rho=0.5$. In our analysis, we fit $\rho$ to the data.

We performed an optimal-extraction \citep{1986Horne} of the SN using the \texttt{Spectral$\_$Extraction-static} \texttt{Python} notebook provided in the JWST pipeline resources \citep{2025Law}. We used the wavelength-dependent \texttt{STPSF} \citep{2014Perrin} as our extraction kernel. \citetalias{2025Siebert} found a host galaxy flux within the slit of F200W $>$ 29.5~mag, which is faint relative to the flux of the SN, with a peak F200W $m_{\text{AB}}=25.77\pm0.02$, so we assume negligible host contamination.

For consistency with the Nearby SuperNova Factory (SNfactory) data used by \citet{2021BooneI}, we account for Galactic extinction by applying the \cite{1994Odonnell} correction using $R_V = 3.1$ and $E(B-V)=0.0182$~mag from the \cite{1998Schlegel} Galactic dust reddening map.\footnote{https://irsa.ipac.caltech.edu/applications/DUST/} We apply the extinction correction to both the optimally extracted JWST 1D spectrum and to the photometry listed in Table~1 of \citetalias{2025Siebert}. At these observer-frame NIR wavelengths this correction is only about 0.005~mag.

\begin{figure}
  \centering
  \includegraphics[width=\columnwidth]{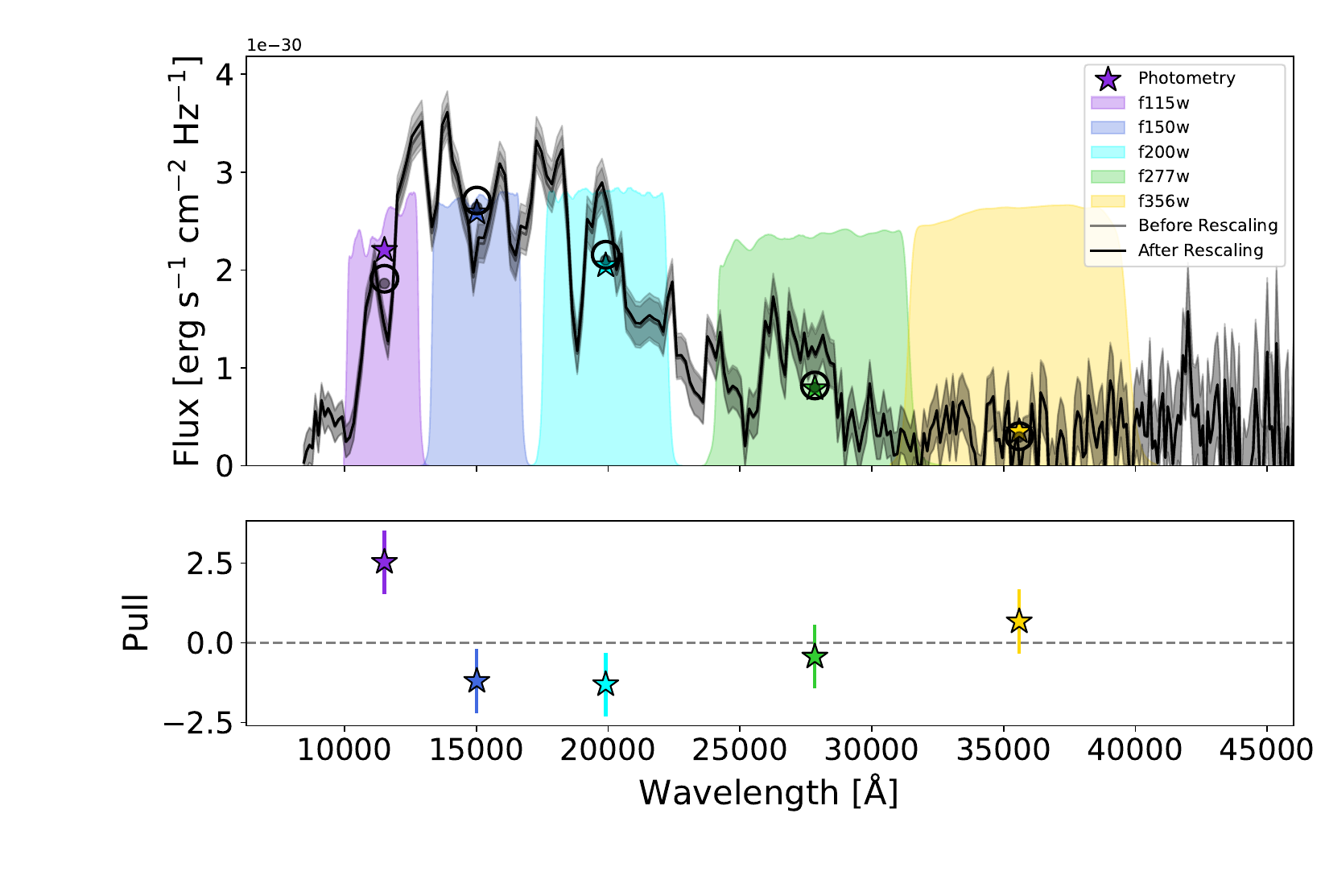}
  \caption{\textbf{Upper:} We show the optimally extracted 1D spectrum (gray line) and the rescaled spectrum (black line) accounting for miscentering in the slit. The optimally extracted spectrum uncertainty bands show the statistical uncertainty, while the rescaled spectrum uncertainty includes the statistical uncertainty and the scale-factor uncertainty added in quadrature. The scale-factor uncertainty is only included for visualization in this plot and is not included at this stage of the analysis, but instead is added in quadrature to other sources of uncertainty to obtain $\Delta\mu$. The transmission curves for the five JWST NIRCam filters (F115W, F150W, F200W, F277W, and F356W) used for the imaging within 34~minutes of NIRSpec spectroscopy are shown in colored bands behind the spectra. Synthetic photometry of the original and rescaled spectra is indicated by closed and open black circles, respectively; the photometry are marked by stars. \textbf{Lower:} We show the pulls of the photometry. These are defined as the residuals (photometry minus rescaled synthetic photometry) divided by their uncertainties. The uncertainties on the pulls are by definition 1.}
  \label{fig:rescaling}
\end{figure}

We then create synthetic photometry by integrating the spectrum over JWST NIRCam filters \citep{2017Hilbert} using \texttt{SNCosmo} \citep{Barbary16}. We do not include F444W in our synthetic photometry because this portion of the spectrum is too noisy. To put the spectrum on the same flux scale as the photometry, we rescale the spectrum by applying a wavelength-independent factor so the de-reddened synthetic photometry matches the de-reddened NIRCam photometry from May 07, 2025. The photometry began $\sim34$~minutes after the spectrum was taken, so it is unnecessary to account for the difference in SN phase between the two observations. The rescaling factor, calculated as the inverse-variance-weighted geometric mean of the flux ratios, where the weights include both the photometric uncertainty and the synthetic photometry uncertainty from the spectrum.

Using the default pipeline-reduced spectrum, this resulted in a rescaling factor of $2.4$. Indeed, in reexamination of Fig.~1 in \citetalias{2025Siebert}, SN\,2025ogs appears miscentered in the slit, explaining this large rescaling factor. Discussion of how we found the correct location of SN\,2025ogs within the slit and the additional analysis steps required, are discussed in Appendix~\ref{app:miscenter}. All following results use a spectrum that is corrected for the discovered offset, rerunning the pipeline with the SN at the slit edge.

Using this updated extracted spectrum, we calculate a rescaling factor of $1.03\pm0.03$. The rescaling when accounting for the slit miscentering is shown in Figure~\ref{fig:rescaling}. We find little evidence supporting the need for wavelength dependent rescaling; the reduced $\chi^2$ of the individual rescaling factor relative to the weighted mean is 2.07 (assuming no correlation between adjacent pixels because including this effect results in a $<0.1\%$ change in the rescaling factor). The synthetic versus filter photometry residuals are all consistent with zero within their uncertainties; the largest deviation is within $\sim2.5\sigma$. 

\subsection{Host Galaxy}
\citetalias{2025Siebert} identified the host galaxy as COSMOS ID 7254. Their SED analysis of the host yielded a photo-$z$ of $z=2.0\pm0.1$, log(sSFR) = 8.6$\pm 0.1$  and log($M_*/M_\odot)=8.5\pm0.6$. They used flat $\Lambda$CDM cosmology with $H_0=70$~km s$^{-1}$ Mpc$^{-1}$, $\Omega_m = 0.315$.

The host galaxy was also observed in the 3D-HST Treasury Survey catalog's coverage of the COSMOS field, identified as 3D-HST ID 4710 \citep{2014Skelton,2012Brammer}. The survey provides Wide Field Camera 3 (WFC3) and Advanced Camera for Surveys (ACS) grism spectroscopy, WFC3 imaging, multi-wavelength photometric catalogs, and derives redshift and stellar mass parameters. The WFC3 G141 grism covers 1.1---1.65 $\mu$m with $R\sim$130 in the primary spectral order \citep{2016Momcheva,2012Brammer}. A distinction is made between high-resolution spectroscopic redshifts, traditionally $z_{\text{spec}}$, and low resolution WFC3 grism spectroscopic redshifts. PDFs for $z_{\text{photo}}$, $z_{\text{grism}}$, and joint grism and photometry $z_{\text{joint}}$ are given in the catalog. The mode and $68\%$~shortest credible interval of each PDF give redshifts of $z_{\text{photo}}=2.096^{+0.208}_{-0.136}$, $z_{\text{grism}} = 2.080^{+0.257}_{-0.015}$, and $z_{\text{joint}}=2.080^{+0.260}_{-0.009}$. The $z_{\text{grism}}$ lower uncertainty is limited by the redshift grid spacing.

Imaging is shown in Figure~\ref{fig:host_gal_loc} and the position of SN\,2025ogs is marked. The host is located at RA=10h00m27.80s Dec=02$^{\circ}$13'30.84'', corresponding to a transient-host projected separation of 0.860", or 7.3~kpc \citep{2014Skelton,2012Brammer}. The separation discrepancy between this measurement and that of 0.969" from  \citetalias{2025Siebert} is likely due to emission line centroiding versus broadband imaging centroiding. 

The SN is also in the direction of the major axis of the purported host galaxy. The second nearest galaxy to the SN (ID 4588, RA=10h00m27.75s, Dec=+02$^{\circ}$13'29.23") has a projected separation of $22.01$~kpc (2.595~arcsec), but is at $z_{\text{grism}}=0.955$. This suggests that 3D-HST ID 4710 (therefore also COSMOS 7254) is the correct host.

\subsection{Weak Lensing Correction}

The COSMOS field has extensive imaging from space, so we use the weak lensing convergence ($\kappa$) map provided in \cite{2026Scognamiglio}. This is instead of the estimated $0.055z$~mag statistical scatter about unity magnification from \cite{2010Jonsson}. SN\,2025ogs is projected within 2' of two X-ray detected groups at $z=0.427$ and $z=0.685$ \citep{2019Gozaliasl}. The X-rays roughly trace the mass of these groups, constraining the position of dominant lenses along the sight-line. Despite the SN's proximity to these groups, it is not in a region of strong lensing, with convergence $\kappa=0.006$. We use the relation $1+2\kappa$~to calculate magnification in the weak shear regime, and then scale the result by 1.5 because the median weak lensing source redshift is $\sim1.15$ but the SN redshift is $\sim2.09$. The resulting weak lensing magnification increases the apparent brightness of the SN, so we apply a +0.019~mag correction.

\section{Twins Embedding Analysis}
The Twins Embedding model is trained on spectrophotometric timeseries of SNe~Ia obtained by the Nearby Supernova Factory (SNfactory) \citep{2002Aldering} using the Super Nova Integral Field Spectrograph (SNIFS) \citep{2004Lantz} on the University of Hawaii 2.2~m telescope on Maunakea. TE first applies the Reading Between the Lines (RBTL) step. This simultaneously measures the brightness and the amount of dust extinction affecting the spectrum relative to the median SNfactory SN, weighting more heavily those spectral regions exhibiting low intrinsic diversity, returning $\Delta m_\text{RBTL}$ and $\Delta \tilde{A}_V$. The SN spectral diversity is then captured by a three-dimensional nonlinear embedding constructed from the de-reddened spectra. This space preserves spectral distances between twin SNe as Euclidean distances and is spanned by three $\xi$ parameters. Gaussian process (GP) regression is used to recover a spectrum as a function of these $\xi$~coordinates and to then predict the magnitude residual, $\Delta m_\text{GP}$, given coordinates in TE space. The standardized magnitude residual for a SN, $\Delta m$, is given by $\Delta m_\text{RBTL}-\Delta m_\text{GP}$.

\subsection{Applying Twins Embedding}
The model of \cite{2021BooneI} is defined for wavelengths set to the restframe and the brightness as it would be observed at $z=0.05$. This definition depends only on knowledge of a redshift. In particular, the value of $H_0$ completely drops out of distance modulus differences, leaving only a dependence on the dark energy equation of state parameters and spatial curvature. Thus we can compare the brightness of SN~2025ogs with the TE model to derive a relative distance modulus, $\Delta \mu$, as the cosmological quantity of interest.

Before fitting, we restrict the JWST spectrum to regions of overlap with the 3450--8400~$\mathrm{\AA}$ rest frame wavelength range of the TE model, resulting in observer frame wavelengths between 13217--32180~$\mathrm{\AA}$ being used. The wavelength range was held fixed when marginalizing over redshift so that the number of data points being compared did not change.

\suppressfloats[t] 
\suppressfloats[b]
\begin{sidewaystable*}
\centering
\caption{Median Posterior Parameter Values using Different Bayesian Priors}
\label{tab:mcmc}
\begin{tabular}{llcccccccc}
\hline\hline
Run Label & \multicolumn{2}{c}{\centerhrulefill\ Priors \centerhrulefill} & $z$ & Phase & $\Delta\tilde{A}_V$ & $\xi_1$ & $\xi_2$ & $\xi_3$ & $\Delta \mu ^{z}_{0.05}$ \\
 & Redshift & Phase [days] & & [days] & [mag] & & & & [mag] \\
\hline
\textit{a} & Flat z & $\mathcal{U}(-5, +5)$ & $2.0831^{+0.0062}_{-0.0055}$ & $4.03^{+0.61}_{-0.72}$ & $-0.312^{+0.099}_{-0.099}$ & $-1.00^{+0.71}_{-0.63}$ & $-0.40^{+0.55}_{-0.55}$ & $-1.68^{+0.72}_{-0.62}$ & $9.24\pm0.13(0.01)$ \\[-0.2ex]
\textit{baseline} & ... & $2.89\pm0.41$ & $2.0872^{+0.0051}_{-0.0055}$ & $3.16^{+0.36}_{-0.37}$ & $-0.277^{+0.092}_{-0.093}$ & $-1.30^{+0.59}_{-0.55}$ & $-0.25^{+0.52}_{-0.54}$ & $-1.97^{+0.65}_{-0.55}$ & $9.25\pm0.13(0.01)$ \\
\textit{c} & Photo z & $\mathcal{U}(-5, +5)$ & $2.0831^{+0.0062}_{-0.0054}$ & $4.03^{+0.61}_{-0.73}$ & $-0.313^{+0.098}_{-0.098}$ & $-1.00^{+0.71}_{-0.61}$ & $-0.39^{+0.55}_{-0.56}$ & $-1.66^{+0.74}_{-0.61}$ & $9.24\pm0.13(0.01)$ \\
\textit{d} & ... & $2.89\pm0.41$ & $2.0871^{+0.0052}_{-0.0054}$ & $3.17^{+0.37}_{-0.37}$ & $-0.277^{+0.091}_{-0.091}$ & $-1.29^{+0.56}_{-0.55}$ & $-0.27^{+0.53}_{-0.54}$ & $-1.98^{+0.68}_{-0.55}$ & $9.25\pm0.13(0.01)$ \\
\textit{e} & Grism z & $\mathcal{U}(-5, +5)$ & $2.0827^{+0.0054}_{-0.0041}$ & $4.06^{+0.57}_{-0.68}$ & $-0.314^{+0.099}_{-0.10}$ & $-0.97^{+0.64}_{-0.58}$ & $-0.42^{+0.52}_{-0.52}$ & $-1.65^{+0.67}_{-0.60}$ & $9.24\pm0.13(0.01)$ \\
\textit{f} & ... & $2.89\pm0.41$ & $2.0872^{+0.0052}_{-0.0055}$ & $3.17^{+0.37}_{-0.37}$ & $-0.279^{+0.094}_{-0.094}$ & $-1.30^{+0.57}_{-0.55}$ & $-0.25^{+0.53}_{-0.53}$ & $-1.98^{+0.64}_{-0.55}$ & $9.26\pm0.14(0.01)$ \\
\textit{g} & Joint z & $\mathcal{U}(-5, +5)$ &$2.0821^{+0.0055}_{-0.0037}$ & $4.08^{+0.57}_{-0.69}$ & $-0.312^{+0.098}_{-0.099}$ & $-0.93^{+0.64}_{-0.58}$ & $-0.42^{+0.53}_{-0.53}$ & $-1.60^{+0.66}_{-0.62}$ & $9.24\pm0.13(0.01)$ \\
\textit{h} & ... & $2.89\pm0.42$ & $2.0871^{+0.0053}_{-0.0054}$ & $3.18^{+0.37}_{-0.37}$ & $-0.276^{+0.091}_{-0.091}$ & $-1.31^{+0.58}_{-0.55}$ & $-0.26^{+0.52}_{-0.54}$ & $-1.97^{+0.67}_{-0.57}$ & $9.25\pm0.13(0.01)$ \\ 
\hline\\
\end{tabular}
\tablecomments{
  \begin{flushleft}
We list the posterior median model parameter values and 16--84 percentile coverage of our MCMC samples using eight different redshift and phase prior combinations. Each combination of priors is labeled run \textit{a} through \textit{h}, where \textit{b} is \textit{baseline} because that is the combination used for the majority of the analysis. The redshift priors come from host redshift PDFs found in the 3D-HST catalog \citep{2016Momcheva,2012Brammer}. They are truncated to non-zero only over the interval [2.0,2.2], matching the constrained redshift range found by \citetalias{2025Siebert}. We report the redshift and phase found for each of these priors. The redshift is then used, along with the photometry, to get a phase estimate using the \texttt{SALT3-NIR} \citep{Pierel22}. All phases are reported in restframe days. The \texttt{SALT3-NIR} phase derived from run \textit{a} is then used as a Gaussian prior in run \textit{baseline}, the phase derived from run \textit{c} is used as a prior in run \textit{d}, and so on. In runs \textit{a}, \textit{c}, \textit{e}, and \textit{g}, we use a uniform prior $\mathcal{U}(-5, +5)$. The relative extinction is in magnitudes, and is negative when there is less extinction than for the median SN used to train the TE model. The three $\xi$ coordinates are dimensionless. $\Delta\mu$ is a derived parameter, and it is the differential distance modulus between the TE reference $z=0.05$ and the posterior median $z$ for the SN. The uncertainty in $\Delta\mu$ comes from the uncertainty on the MCMC posterior, the GP correction, the Twins Embedding unexplained dispersion \citep{2021BooneII}, the weak lensing correction uncertainty, and rescaling uncertainties. The first uncertainty is statistical while the second number in parentheses is systematic, see Section~\ref{sec:uncertainty}. We list a further breakdown of the uncertainties in Table~\ref{tbl:error_budget}.
\end{flushleft}
}
\end{sidewaystable*}

\subsection{Determining Standardization Parameters}
\begin{figure*}
  \centering
  \includegraphics[width=2.2\columnwidth]{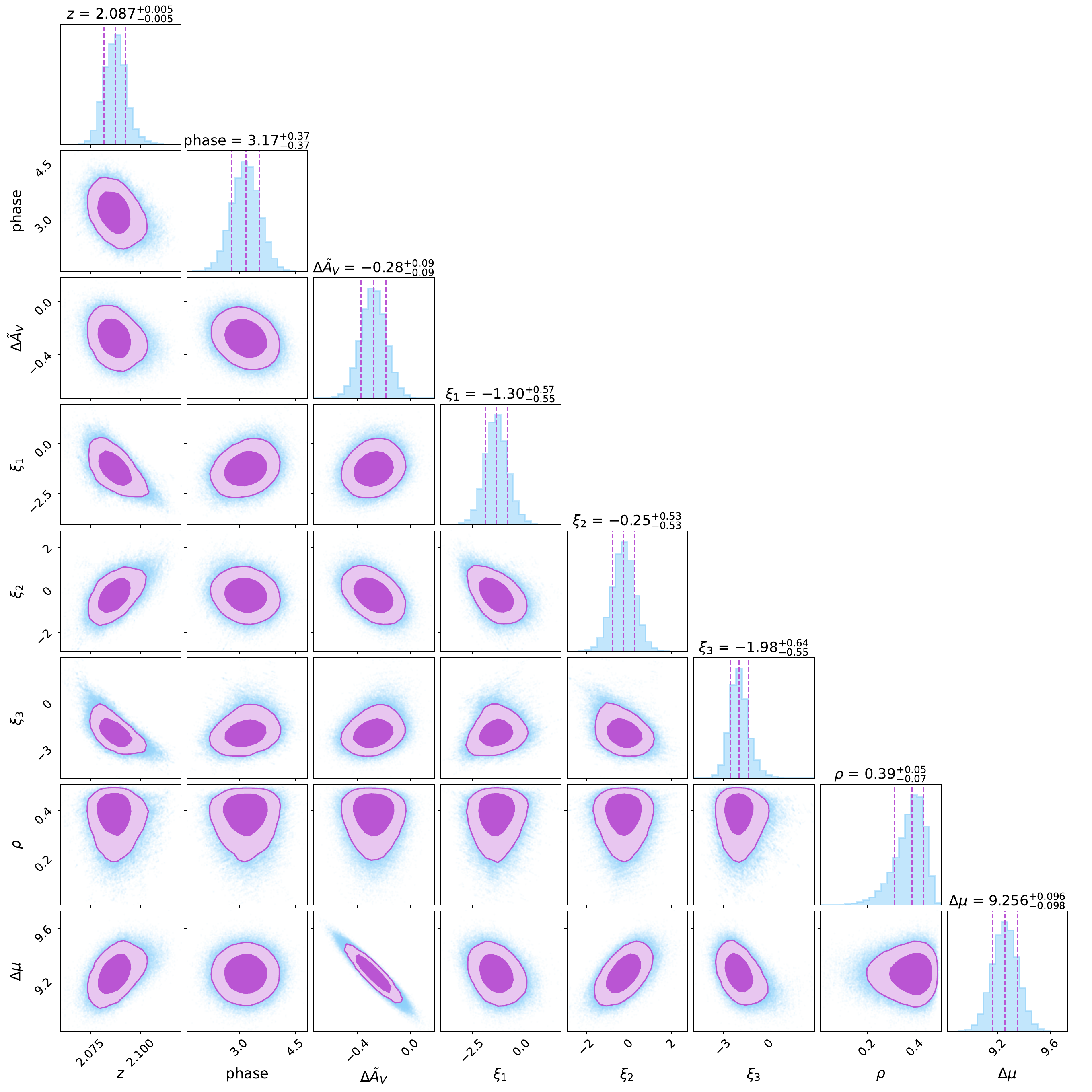}
  \caption{Our MCMC results for SN\,2025ogs using Twins Embedding method and the \textit{baseline} prior combination. $\rho$ is constrained $0<\rho$. The phase is shown in restframe days. It can be seen that all three $\xi$ parameters are correlated with redshift due to its effect on the resulting rest-frame wavelengths, especially of the spectral features correlated with the $\xi$ components, shown in Fig.~10 of \cite{2021BooneI}. The values of the $\xi$ parameters are not strongly correlated with the phase or $\Delta\tilde{A}_V$ of the supernova. The final result, $\Delta\mu$, the differential distance modulus between $z=0.05$ and the SN redshift ($z\sim2.09$), is a derived parameter.}
  \label{fig:mcmc_corner}
\end{figure*}

We determined the TE standardization parameter probability distribution functions using MCMC to probe the multi-dimensional parameter space. We fit for eight parameters. Seven were required by the Twins Embedding model: $z$, phase, $\Delta m_{\text{RBTL}}$, $\Delta\tilde{A}_V$, $\xi_1$, $\xi_2$, $\xi_3$. The eighth parameter was $\rho$, which accounted for the cross-pixel correlation introduced when the spectrum was resampled. The final result, $\Delta \mu$, included in Figure~\ref{fig:mcmc_corner} is a derived parameter.

All parameters began with uniform priors, the results labeled ``a'' in Table~\ref{tab:mcmc}. We constrained the phase to a window of $\pm5$ days, the limits of the TE model. \citetalias{2025Siebert} fit SN\,2025ogs with a template of SN\,2011fe at $+2.8$ days, comfortably within this range. We restricted the bounds of the parameter space of the MCMC to explore the redshift region [2.0,2.2] that \citetalias{2025Siebert} had previously explored over a fine grid. We proceed without using the \citetalias{2025Siebert} best-fit redshift value because the miscentering in the slit suffered by SN\,2025ogs leads to a wavelength shift which then affects redshift. We also investigate how the application of different host-galaxy redshift priors affect our results.

We used \texttt{emcee} to generate our MCMC samples. We used 32 walkers, each with a burn in of 500 steps and a production chain of 12000 steps. All runs converged, having a Gelman-Rubin convergence statistic \citep{Gelman92} $\hat{R} < 1.01$~and a chain length greater than $50\times$ the mean autocorrelation time for each parameter. 

\begin{figure}
  \centering
  \includegraphics[width=0.96\columnwidth]{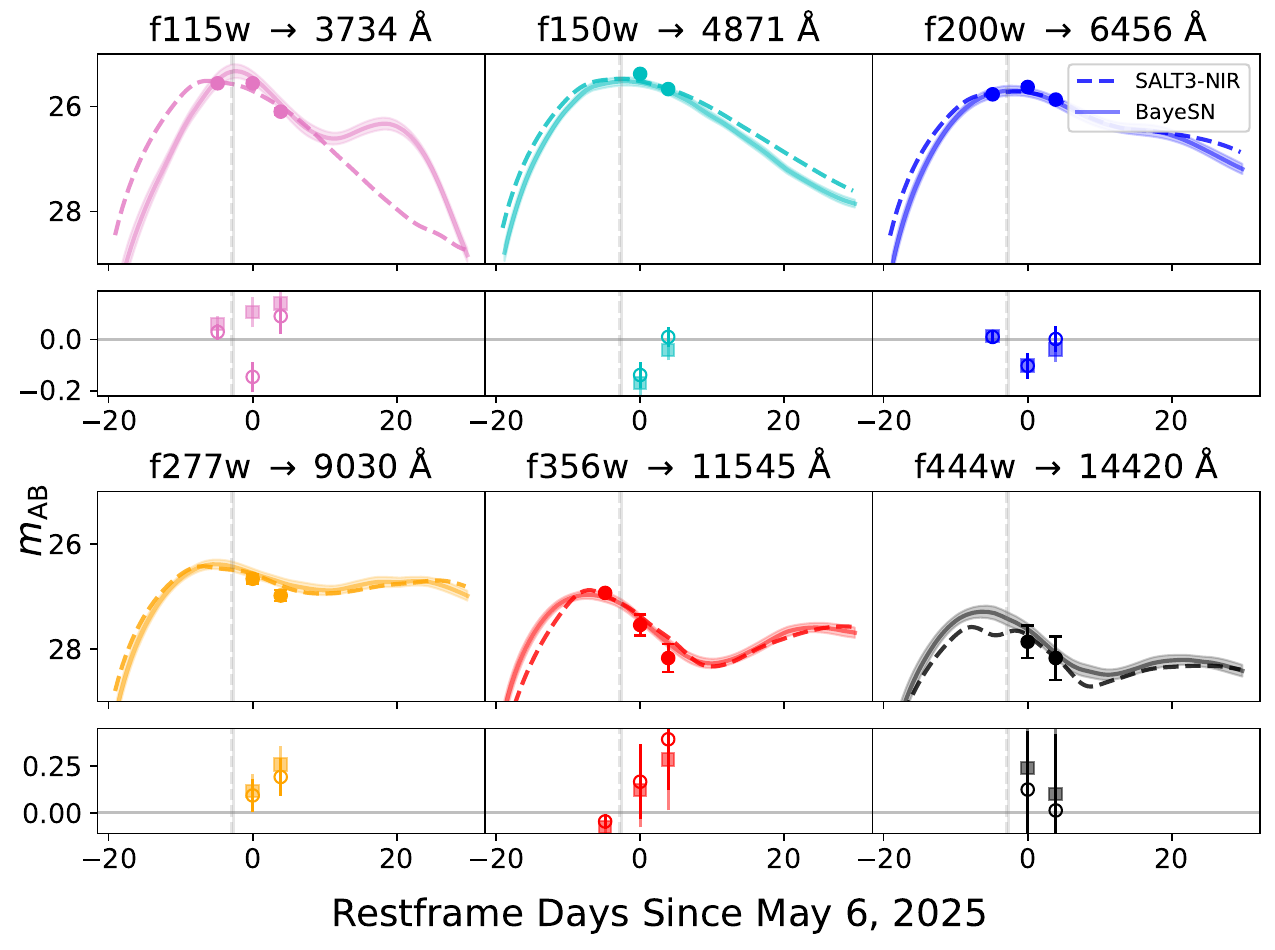}
  \caption{Fit light curves shown in the SN restframe, using $z=2.0831$, the redshift found with uniform redshift and phase priors (``a'' in Table~\ref{tab:mcmc}). The days in the SN restframe are marked relative to MJD 60802, corresponding to the date of the NIRSpec observation. The lower panels show the residuals. Filled squares are the \texttt{BayeSN} residuals and the open circles are the \texttt{SALT3-NIR} residuals. The vertical gray lines indicate $t_0$, the time of B-band maximum, solid for \texttt{BayeSN} and dashed for \texttt{SALT3-NIR}.}
  \label{fig:lightcurve}
\end{figure}

Using uniform priors for all parameters, the MCMC found an initial best-fit redshift of $z = 2.0831$, given in the row labeled ``a'' in Table~\ref{tab:mcmc}. This value is in excellent agreement with the COSMOS-3D value --- and significantly offset from the S26 redshift.

\begin{figure}
  \centering
  \includegraphics[width=.9\columnwidth]{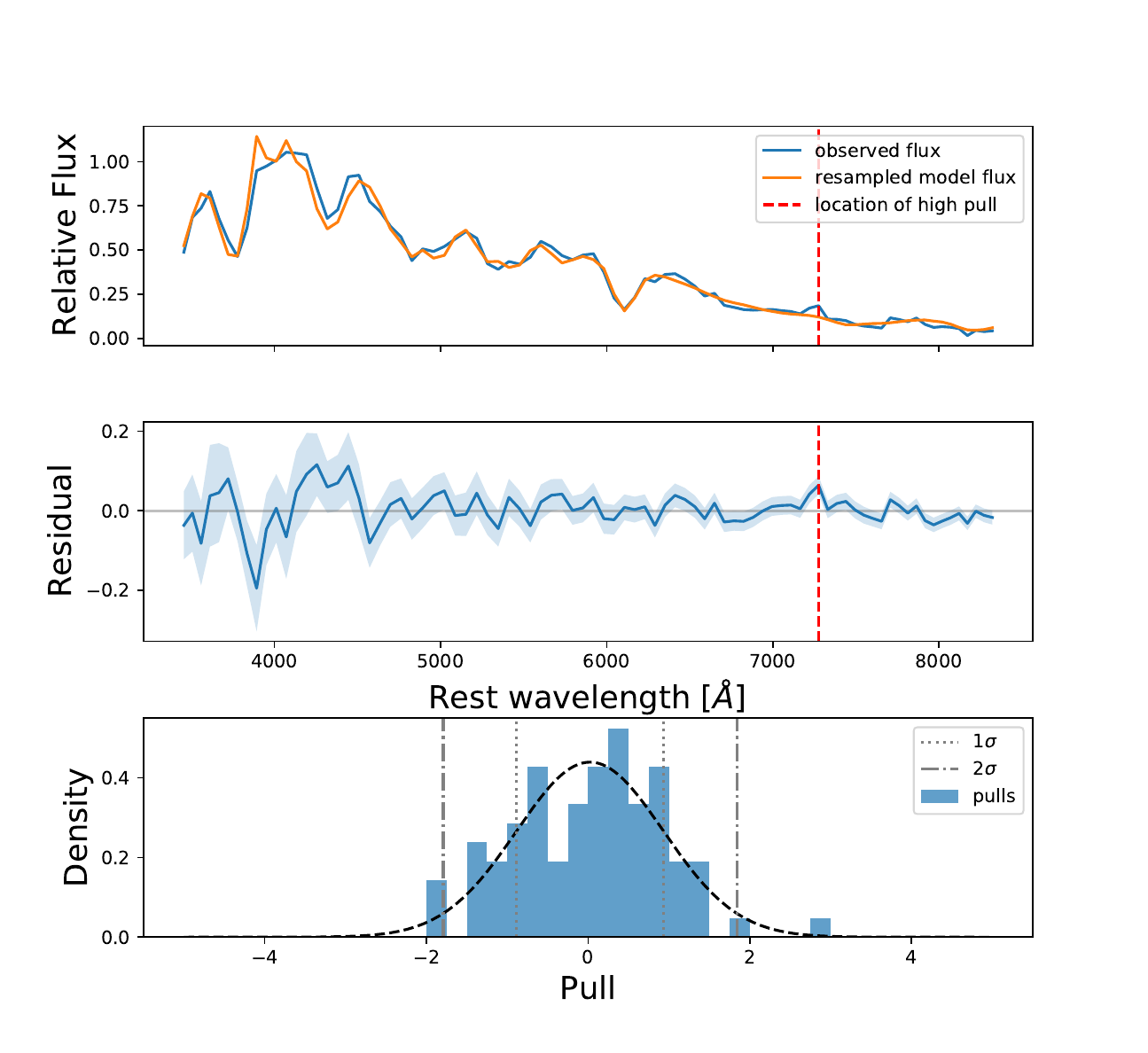}
  \caption{\textbf{Upper:} The extracted, Galactic-extinction-corrected JWST NIRSpec spectrum shifted into the restframe (blue), then compared to the rebinned TE model spectrum (orange) using the posterior median parameter values from \textit{run a}. \textbf{Middle:} The residuals (data - model) with uncertainty shown by the light blue band. The uncertainty is defined by $\sqrt{\sigma_{model}^2+\sigma_{obs}^2}$ per wavelength bin. \textbf{Lower:} A histogram showing the distribution of pulls of the spectrum. A Gaussian fit to all the pulls has a mean of 0.02 and a $\sigma=0.86$, shown plotted in black. The one and two sigma lines are indicated by gray lines. A point of high pull sits at $+2.82$, about $3.3~\sigma$ from the mean. The red dashed line in the upper two panels shows the location of this highest-pull point.
  }
  \label{fig:pull}
\end{figure}

We use two photometric light curve fitters, \texttt{BayeSN} \citep{Mandel22,Ward23,Grayling24} and \texttt{SALT3-NIR} \citep{Pierel22}, to fit the light curve points using the initial best-fit redshift, shown in Figure~\ref{fig:lightcurve}. The \texttt{SALT3} \citep{2021Kenworthy} wavelength range includes rest frame $i$ and $z$ band photometry, and we specifically used \texttt{SALT3-NIR} \citep{Pierel22} for this analysis. We also fit using \texttt{BayeSN} for consistency with the analysis performed by \citetalias{2025Siebert}. We note that the BayeSN fit produces a secondary maximum in F115W, corresponding to a central restframe wavelength of $3734~\mathrm{\AA}$; while \cite{2006Kasen} show that there is a secondary maximum due to the ionization of iron group elements in the ejecta, it should be visible only in the restframe NIR. Thus this feature in the BayeSN fit is likely spurious.

These light curve fitters predict that the spectrum was taken $2.9\pm0.4$ days (\texttt{SALT}) and $2.6\pm0.3$ days (\texttt{BayeSN}) after $B$-band peak. Using all 15 photometric  points, both models are consistent with the data: the \texttt{SALT3-NIR} fit has a $\chi^2_{\nu} = 1.76$, while the \texttt{BayeSN} light curve fit has a $\chi^2_{\nu} = 1.39$. The two models calculate covariance differently, so we compare the deviance, $-2\ln(\mathcal{L})$, of the two models, giving $-21.02$ (\texttt{SALT3-NIR}) and -18.01 (\texttt{BayeSN}), indicating a slight preference to use the \texttt{SALT3-NIR} fit. We then reran the MCMC using the \texttt{SALT3-NIR} fit as a clipped Gaussian phase prior, ensuring only the valid $\pm5$ restframe day parameter space is explored. The results of the MCMC chain for this prior combination are shown in Figure~\ref{fig:mcmc_corner} and Table~\ref{tab:mcmc} in the row labeled as \textit{baseline}.

The optimally extracted spectrum shows an unexpected outlier relative to the best fit spectrum at 2.79~$\mu$m in the observer frame (7276~$\mathrm{\AA}$ in the rest frame). Although S200A1~has features that affect throughput near the edges, our source sits at a position in the slit that is unaffected by this non-uniformity. Since SN~2025ogs was observed with the prism, the flat fielding is done using fixed-slit SFLAT model fast variation curve \citep{jdox_nirspec_fixed_slits}. This smooth curve could not cause this bump in the spectrum and there are no masked pixels from the data quality array in that column. Looking at the 2D data, the spectrum at 7290~$\mathrm{\AA}$ in the rest frame is wider in its spatial extent by two pixels over a very limited spectral range. One pixel had a $>3~\sigma$ pull, corresponding to this peak, as seen in Figure~\ref{fig:pull}.\footnote{Here, we define pull as the difference between the point and expected value, divided by its uncertainty.} We do not find clear justification to mask the point: running our analysis pipeline while masking that point shifted the final delta distance modulus by only 0.01~mag.

We reran the MCMC with the three redshift PDFs from the 3D-HST catalog \citep{2016Momcheva,2012Brammer} calculated using LePhare \citep{2011Arnouts}: z$_\text{photo}$, z$_\text{grism}$, and z$_\text{joint}$. The results of all these MCMC runs are shown in Table~\ref{tab:mcmc}. Each run found $\rho \sim 0.4$, consistent with the pixel correlation of $\sim0.4$ found by \cite{2013Rubin} for \textit{Hubble Space Telescope} spectroscopy.

\subsection{Uncertainty Budget}\label{sec:uncertainty}
To obtain the uncertainty on the full $\Delta\mu$ in Table~\ref{tab:mcmc} and Figure~\ref{fig:mcmc_corner}, we must account for the uncertainty in all steps of this analysis. We include the uncertainty from the Twins Embedding GP, the posterior uncertainty from the MCMC, the unexplained dispersion from the Twins Embedding \citep{2021BooneII}, uncertainty in our weak lensing correction, NIRSpec/NIRCam rescaling uncertainty, NIRCam flux calibration uncertainty, and CALSPEC calibration uncertainty (see Table~\ref{tbl:error_budget}).

\begin{deluxetable}{lc}
\tablecaption{SN 2025ogs Uncertainty Budget for $\Delta\mu$ \label{tbl:error_budget}}
\tablewidth{0pt}
\tablehead{
\colhead{Source} & \colhead{Uncertainty [mag]}
}
\startdata
\sidehead{Statistical}
\hspace{1em}MCMC posterior & 0.097 \\
\hspace{1em}TE unexplained dispersion & 0.083 \\
\hspace{1em}NIRSpec/NIRCam rescaling & 0.031 \\
\hspace{1em}Weak lensing & 0.010 \\
\cmidrule(l{1em}r{2em}){1-1} \cmidrule(l{2em}r{2em}){2-2}
\hspace{1em}Subtotal & 0.132 \\
\sidehead{Systematic}
\hspace{1em}NIRCam calibration & 0.014 \\
\hspace{1em}CALSPEC calibration & 0.003 \\
\cmidrule(l{1em}r{2em}){1-1} \cmidrule(l{2em}r{2em}){2-2}
\hspace{1em}Subtotal & 0.014 \\
\enddata
\tablecomments{Subtotals are quadrature sums of the components in each group. The TE unexplained dispersion includes the GP prediction uncertainty from the reference sample but has peculiar velocity removed.}
\end{deluxetable}

\cite{2025Siebert} reduced the NIRCam photometry using context file \texttt{jwst\_1126.pmap}, but the most recent \texttt{JWST} NIRCam absolute flux calibration uses \texttt{jwst\_1490.pmap} \citep{2026Boyer}. We calculate the estimated uncertainty by weighting the per-filter zero-point changes between the two context files by the photometric uncertainties. We take half this difference, 0.014~mag, as the systematic uncertainty due to NIRCam calibration.

Similarly, while both JWST and the TE model are on the CALSPEC flux system \citep{Buton2013, Rubin2022}, there is some uncertainty between the observer-frame optical wavelengths covered by the TE model and the NIR wavelengths of the SN~2025ogs NIRSpec spectrum. We use the most recent version of the CALSPEC covariance matrix of \citet{Bohlin2020}\footnote{WDcovar\_002.fits at https://archive.stsci.edu/hlsps/reference-atlases/cdbs/current\_calspec/} to estimate an added uncertainty of 0.003~mag in the relative distance modulus. This is the uncertainty from the combined differences in both the relative zeropoints and the colors, and turns out to be small.

We do not apply any correction for the host mass step because a cosmological analysis using the TE method is less sensitive to astrophysical biases compared to those using \texttt{SALT}. The host mass step using the TE space was negligible compared to that of \texttt{SALT2} standardization on the same data set \citep{2021BooneII}. \cite{2025Ganot} used a volume-limited sample of 209 SNe from the ZTF SN~Ia DR2 and found the computed host mass step after standardization was consistent with zero. 

\begin{figure}
  \centering
  \includegraphics[width=0.95\columnwidth]{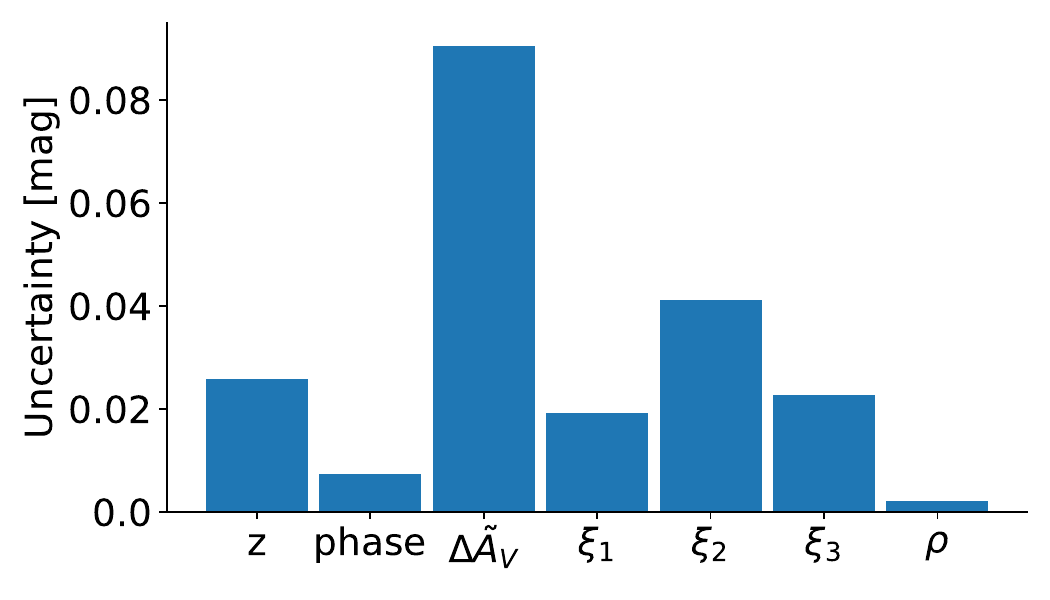}
  \caption{Each parameter's contribution to the $\Delta m_{\text{RBTL}}$ uncertainty is shown above. $\Delta \tilde{A}_V$ is the strongest contributor to uncertainty. Beyond that, improved measurements of the $\xi$-parameters and $z$ would also decrease the magnitude uncertainty.}
  \label{fig:scatter}
\end{figure}

Since the uncertainty of the posterior is the largest source of uncertainty outside of the TE unexplained dispersion, in Figure~\ref{fig:scatter} we break down the contribution of other parameters to the $\Delta m_{\text{RBTL}}$ scatter. $\Delta \tilde{A}_V$ is the strongest contributor, followed by $\xi_2$, $z$, then $\xi_3$.

\section{Discussion}
\begin{figure*}
  \centering
  \includegraphics[width=2\columnwidth]{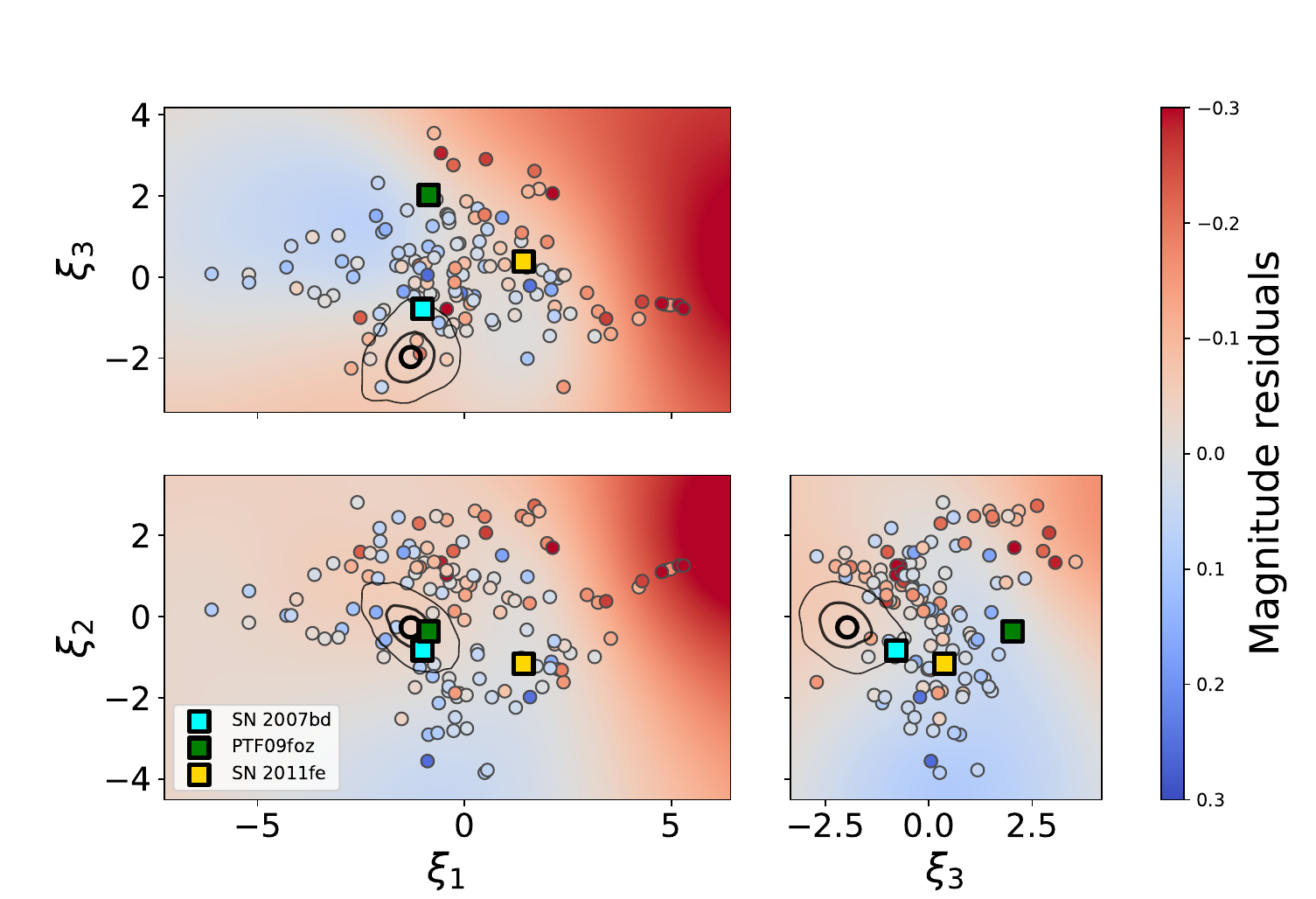}
  \caption{Twins embedding coordinates of SN\,2025ogs (marked with an open black circle) found from running the MCMC using the \textit{baseline} priors indicated in Table~\ref{tab:mcmc}. The face color of the other scatter points are the RBTL magnitude before the GP correction is applied so that the behavior of the TE space is apparent. 1 (thick line) and 2~$\sigma$ (thin line) contours are overlaid on the SNfactory data. The smooth background indicates the GP magnitude correction prediction given the values of two $\xi$ components while the third is held at its median posterior value. The nearest SN in the TE space, SN\,2007bd, is shown in blue. PTF09foz (green) has a nearly identical $\xi_2$ (correlated with stretch) to SN\,2025ogs, but has different values of the other two $\xi$ coordinates. SN\,2011fe, the comparison used in \citetalias{2025Siebert}, is shown in gold.}
  \label{fig:embedding_space_coords}
\end{figure*}

We start with a discussion of the results using the \textit{baseline} prior combination from Table~\ref{tab:mcmc}, showing the results of Twins Embedding without precise host redshift information. SN\,2025ogs falls on the border of the core normal and broad line \citep{2006Branch} regions of the TE space, as shown in \cite{2021BooneI} Figure~12. Its position relative to the SNfactory SNe~Ia is shown in Figure~\ref{fig:embedding_space_coords}.

\begin{figure}
  \centering
  \includegraphics[width=0.96\columnwidth]{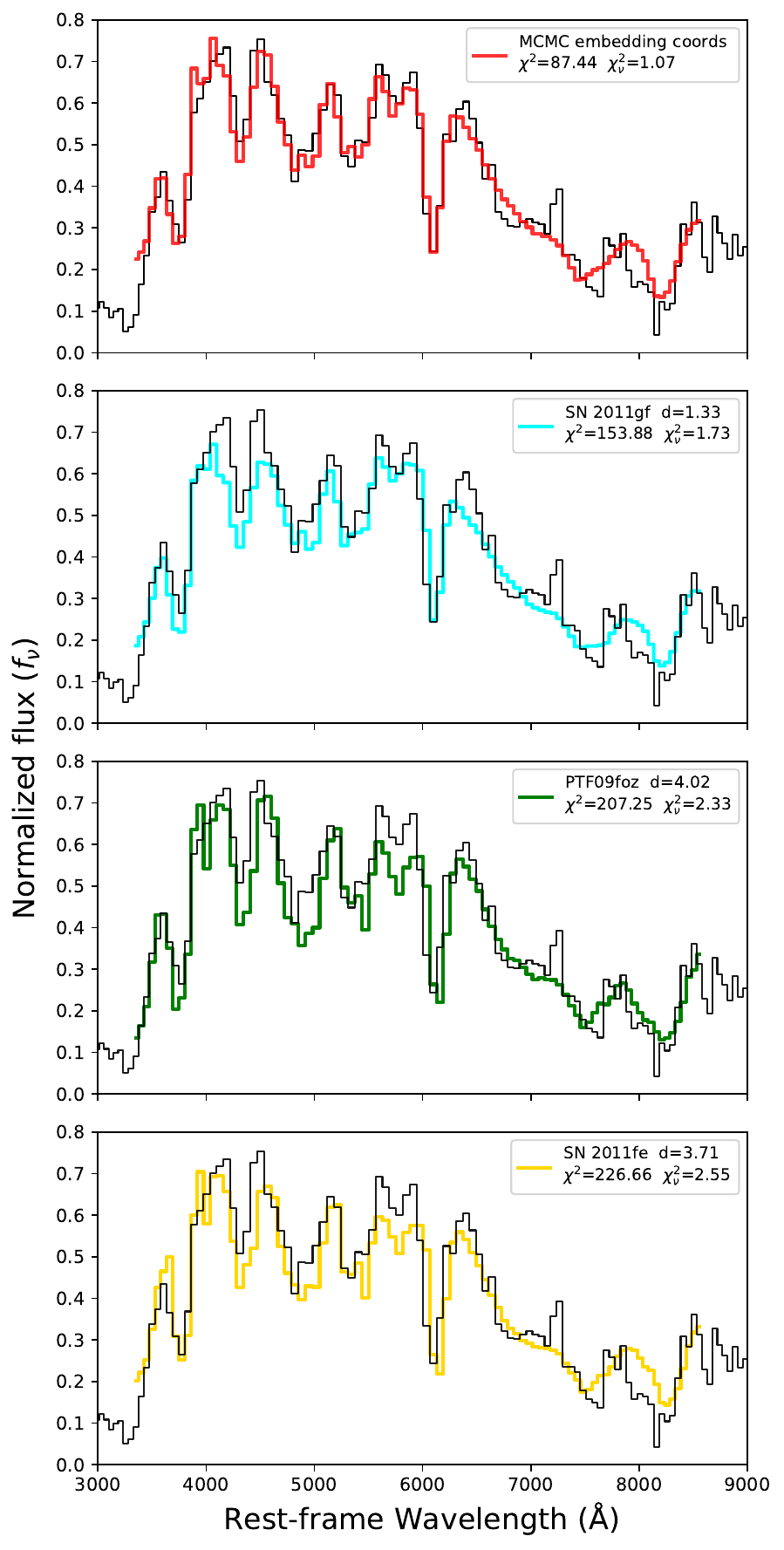}
  \caption{Comparison of the extracted JWST spectrum (black line) to our best fit model, and comparison to discrete SN~Ia spectra. The panels compare, from top to bottom, the spectrum using the median coordinates of the posterior distribution, the nearest neighbor in TE space from \cite{2021BooneI}, a SN with similar stretch but different $\xi_1$ and $\xi_3$, and the SN\,2011fe template spectrum used in the \citetalias{2025Siebert} analysis. The $\chi^2$, $\chi^2_\nu$, and unitless Euclidean distance in embedding space, $d$, are shown in the legend.}
  \label{fig:nearest_spectra}
\end{figure}

In Figure~\ref{fig:nearest_spectra} we compare the extracted JWST spectrum to the spectrum from the posterior median TE fit coordinates, then to specific SNfactory spectra. In order to make these discrete comparisons, the SNfactory spectra were phase evolved to the best-fit TE model phase, then binned in wavelength to match the NIRSpec spectral binning. The TE model spectrum provides the best fit to the observed spectrum, with a $\chi^2=87.44$ and $\chi ^2_{\nu}=1.07$. We also compare to the nearest neighbor as determined by the Euclidean separation in $\xi$-space. SN\,2007bd \citep{Arbour07} is classified as normal Type~Ia and has a $\chi^2$ ($\chi ^2_{\nu}$) of 153.88 (1.73). PTF09foz \citep{2009Nugent} has a nearly identical $\xi_2$ coordinate (related to light curve shape) but different $\xi_1$ and $\xi_3$ coordinates. It has a $\chi^2$ ($\chi^2_{\nu}$) of 207.25 (2.33). We also compare to SN\,2011fe at +2.8 days \citep{2014Mazzali}, the template that \citetalias{2025Siebert} used in their analysis, which has a $\chi^2 = 226.66$ and $\chi^2_{\nu}=2.55$.

\begin{figure}
  \centering
  \includegraphics[width=0.8\columnwidth]{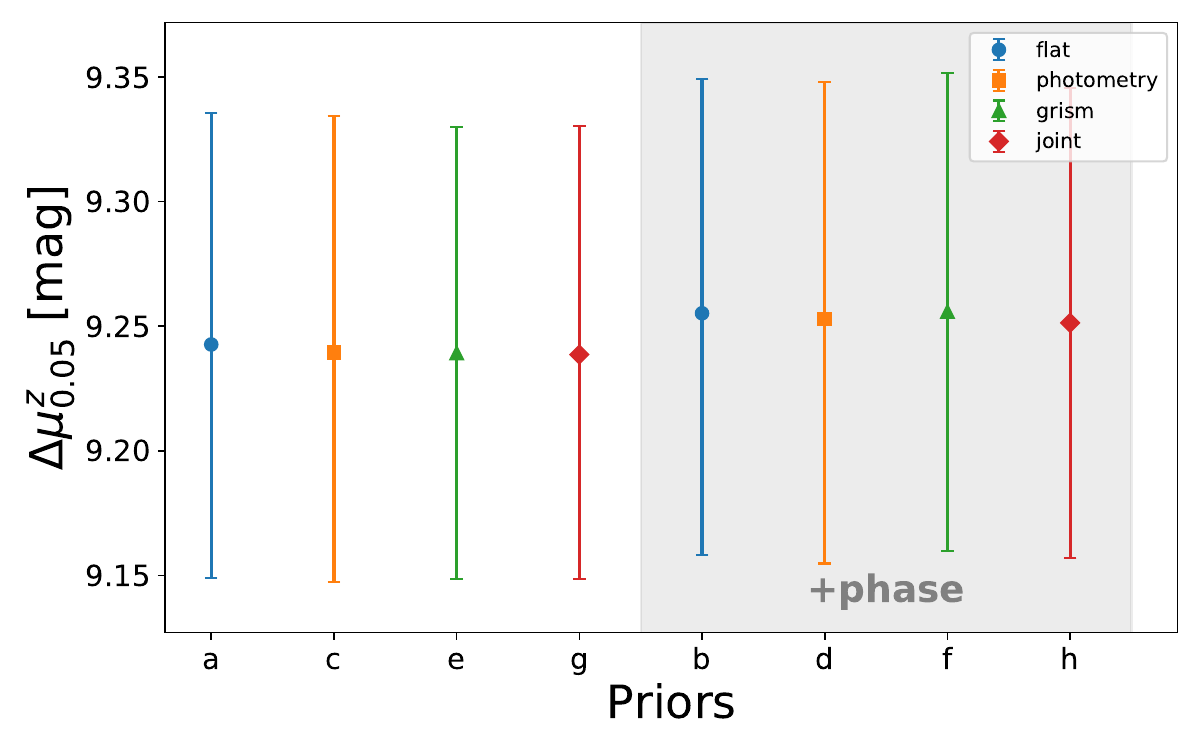}
  \caption{The differential distance modulus $\Delta \mu$~for each of the sets of priors. Uniform phase priors are on the left, Gaussian phase priors are on the right. The error bars show the $1\sigma$ uncertainty from the combined posterior of the MCMC and the GP.}
  \label{fig:total_corrections}
\end{figure}

We include the posterior medians and 16-84 percentile bounds, along with the \texttt{SALT3-NIR} phase prior, if used, in Table~\ref{tab:mcmc}. The phase priors are found by using the median redshift given a host redshift prior, then using that in the \texttt{SALT3-NIR} fit to obtain the Gaussian prior. Regardless of the priors used, $|$GP correction$| < 0.02$~mag. SN\,2025ogs falls in a location of $\xi$-space where the standardized distance modulus is weakly dependent on $\xi$. Figure~\ref{fig:total_corrections} shows the $\Delta \mu$ for all eight different priors. Since the data are identical and only the priors change, the different rows of $\Delta \mu$ in Table~\ref{tab:mcmc} are highly correlated. The $0.005$~mag scatter across the different combinations supports that. Without the phase constraint, the different host redshift priors have a scatter of 0.002~mag. The $\Delta\mu$ using Gaussian priors on phase also has a scatter of $0.002$~mag.

Even though SN\,2025ogs exploded when the universe was only 25\% of its present age, application of the Twins Embedding method shows that its spectrum is in excellent agreement with nearby SNe. This result is robust to different phase and redshift prior choices. Given this remarkably good agreement with the TE model of nearby SNe, we use the TE magnitude standardization to extend our analysis to include a cosmological measurement.
We calculate a differential distance modulus $\Delta \mu = 9.24\pm0.13 (\text{stat}) \pm 0.01 (\text{sys})$ for the \textit{baseline} case in Table~\ref{tab:mcmc}. This is the distance modulus between $z=0.050$ and $z=2.087$, and its value depends on $w_0$, $w_a$ and $\Omega_k$. This constitutes the first cosmological measurement using the TE standardization method.

We next translate this to a value that can be plotted on a traditional Hubble Diagram by adding a value for $\mu_{\rm ref}(z=0.05)$ to our $\Delta\mu$. Here, we use constraints on cosmological parameters from \cite{2026Rubin}. We calculate $\mu_{\rm ref}(z=0.05)$ using three different combinations of probes from Table~4 of \cite{2026Rubin}, all fit for flat $w_0w_a$ cosmology. Using SNe+BAO+CMB, the total distance modulus $\mu = 46.08\pm 0.14$(stat)$\pm0.01$(sys). Using SNe+BAO+CMB+$H_0^{\rm TRGB}$ instead we obtain $\mu = 46.06\pm0.14$(stat)$\pm0.01$(sys), while using SNe+BAO+CMB+$H_0^{\rm Ceph.}$ we obtain $\mu =45.99 \pm 0.14$(stat)$\pm0.01$(sys). The additional statistical uncertainty comes from the cosmologies. We emphasize that these cases are meant to illustrate how one would use our $\Delta\mu$ cosmological measurement. We plot SN\,2025ogs on the Hubble Diagram using the Union3.1+UNITY1.8 distance modulus found using SNe+BAO+CMB combination for $\mu_{\rm ref}(z=0.05)$.

\begin{figure*}
  \centering
  \includegraphics[width=1.95\columnwidth]{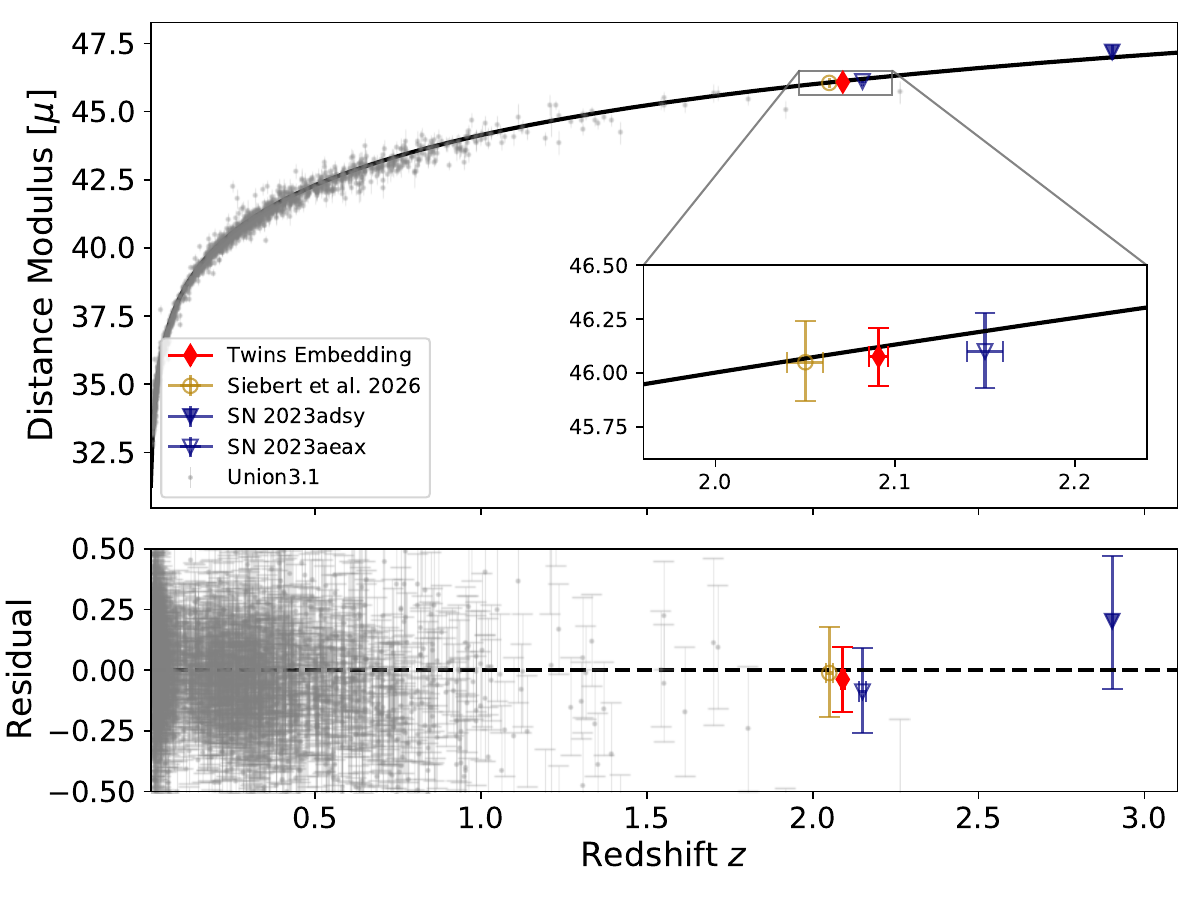}
  \caption{The distance moduli from this analysis (red diamond) and from \citetalias{2025Siebert} (open gold circle) are plotted on a Hubble Diagram. There is no artificial offset in $z$ between the two; we let the redshift vary in our analysis and are plotting our best fit. The two other $z>2$ SNe~Ia, SN\,2023adsy and SN\,2023aeax, are plotted as blue downwards triangles, closed and open, respectively. SNe~Ia from the Union3.1 sample are plotted as gray circles. The Union3.1 best-fit $w_0w_a$ cosmology is plotted as a solid black line.  Residuals are plotted in the lower panel. It can be seen that the point from this analysis has the smallest error bars, reducing the uncertainty on the previous analysis by 27\%, leading to $1.9\times$ the statistical power.}
  \label{fig:hubble}
\end{figure*}

In Figure~\ref{fig:hubble}, we include the point from \citetalias{2025Siebert} for comparison of the standardization techniques. The two SN\,2025ogs points are offset in redshift due our correction for the wavelength error induced by miscentering. We also include the light-curve standardized SNe~Ia used in the Union3.1 analysis \citep{2026Hoyt} and the two other light-curve standardized $z>2$ SNe~Ia from JWST, SN\,2023adsy and SN\,2023aeax. We plot the Union3.1 SNe and SN\,2023adsy using the latter's Tripp \citep{1998Tripp} standardization parameters, while the \citetalias{2025Siebert} and SN\,2023aeax are plotted using their BayeSN-derived distance modulus. 

The Twins Embedding $\mu$ is consistent with the distance modulus obtained by fitting light curves \citepalias{2025Siebert}, however, the uncertainties from this analysis are notably smaller than those of all other high-$z$ points on this plot.
Using spectral standardization instead of template fitting, we obtain $27\%$ smaller uncertainty on $\mu$, with our distance having $\sim1.9\times$ more statistical weight. 

\section{Conclusions}
For the first time, we measure the distance to a high-$z$ supernova using Twins Embedding by applying it to a JWST NIRSpec spectrum. At $z=2.087$, this SN spectrum strongly resembles a normal Type~Ia, with a $\chi^2_{\nu}=1.07$ when compared to the best-fit spectrum using the $\xi$ coordinates from our \textit{baseline} priors (see Table~\ref{tab:mcmc}). Our redshift, which accounts for the source misalignment in the slit, agrees with the host redshift. We report a differential distance (between $z=0.05$ and $z=2.087$) modulus of $\Delta \mu_{0.05}^{2.087} = 9.24\pm0.13 (\text{stat}) \pm 0.01 (\text{sys})$. We show this result to be insensitive to our choice of priors.

We find that these results agree with the previous analysis for the distance of this SN by \citetalias{2025Siebert}, which used light curve based standardization, but substantially decrease the error bars. The best fit SN modeled with Twins Embedding gives a $\chi_{\nu}^2=1.07$ while the \citetalias{2025Siebert} template spectrum had a significantly higher value of $\chi_{\nu}^2=2.55$. In contrast with S26, by correcting for the effect of miscentering, we obtain a redshift in excellent agreement with the redshift of the likely host galaxy.

Our analysis therefore strengthens the claim that this high-$z$ SN spectrum is like the spectrum of a nearby SN. Additionally, the TE method provides $\sim$1.9 times more statistical weight than light curve fitting does. This stronger statistical weight from spectrophotometry is achieved even with spectroscopic data that was not optimally observed for this TE methodology. As Figure~\ref{fig:scatter} shows, improving our constraints on $\Delta\tilde{A}_V$, the $\xi$-parameters, and $z$ will be most impactful for observations of future SNe~Ia, and this can be achieved by obtaining higher SNR spectrophotometry. Better centering in the slit will also help significantly by reducing the slit loss and wavelength uncertainty.

Since this method has been shown to work at low-$z$ in \cite{2021BooneII} and high-$z$ in this work, TE could be applicable to SNe across all redshifts at which they can currently be observed. If future SNe have spectra near peak but lack a strong redshift prior and well-sampled light curve, Twins Embedding can standardize SNe that other techniques would struggle with. This will be especially valuable for supernovae that occur in low activity regions of the LSST Wide Fast Deep \citep{2019Ivezic}, which will only be monitored at a $\sim10-15$~day cadence, but for which ground-based telescopes such as DESI can efficiently provide spectra \citep{Truong2026}. Future space-based data can also be used; \cite{2025Rubin} derive projected cosmological constraints from Roman prism observations using their ``twins-lower'' simulation. The \textit{Lazuli Space Observatory} (\citealt{roy26}, Perlmutter et al. in prep) is designed to observe many SNe~Ia with an integral field spectrograph, which will make the data spectrophotometric. 

Applying the Twins Embedding to a larger data set of SNe~Ia with high SNR spectra near peak will provide more information about the redshift evolution of supernova demographics and tighten constraints on the dark energy equation of state.
 
\begin{acknowledgments}
This work was supported in part by the Director, Office of Science, Office of High Energy Physics of the US Department of Energy under contract No. DE-AC025CH11231. This work was supported in part by Schmidt Sciences. We thank Tony Keyes from the STScI helpdesk for his thoughtful discussion about the target acquisition process for SN\,2025ogs. This work is based in part on observations made with the NASA/ESA/CSA James Webb Space Telescope. The data were obtained from the Mikulski Archive for Space Telescopes at the Space Telescope Science Institute, which is operated by the Association of Universities for Research in Astronomy, Inc., under NASA contract NAS5-03127 for JWST. These observations are associated with programs 5893 and 5324. This work is based in part on observations taken by the 3D-HST Treasury Program (GO 12177 and 12328) with the NASA/ESA HST, which is operated by the Association of Universities for Research in Astronomy, Inc., under NASA contract NAS5-26555.  It is also based on observations collected at the European Southern Observatory under ESO programme ID 179.A-2005 and on data products produced by CALET and the Cambridge Astronomy Survey Unit on behalf of the UltraVISTA consortium. We acknowledge the use of Claude Opus 5.5 to aid in the formatting of Figures 7, 9, and 10, and for an initial check for typographical errors. The text and ideas are original to the authors.
\end{acknowledgments}

\facilities{JWST(NIRSpec, NIRCam), HST(WFC3,ACS)}

\software{Astropy \citep{2013AstropyCollaboration}, emcee \citep{2013Foreman-Mackey}, LePhare \citep{2011Arnouts}, Matplotlib \citep{2007Hunter}, Numpy \citep{20112VanDerWalt}, SciPy \citep{2020Virtanen}, SNCosmo \citep{2025Barbary}, STPSF \citep{2014Perrin}}

\appendix
\section{Miscentering in the slit}\label{app:miscenter}
To flux-calibrate the pipeline-extracted spectrum using the NIRCam photometry, a rescaling factor of 2.4 was needed. NIRCam is designed to be flux calibrated within $5\%$ and NIRSpec within $10-15\%$ \citep{2022Gordon}. This large rescaling value was unexpected. In Fig.~1 in \citetalias{2025Siebert}, the SN appeared to be miscentered.

NIRSpec Wide Angle Target Acquisition (WATA)\footnote{https://jwst-docs.stsci.edu/jwst-near-infrared-spectrograph/nirspec-operations/nirspec-target-acquisition/nirspec-wide-aperture-target-acquisition} uses an acquisition star to confirm the pointing and then slews to the desired target. For SN\,2025ogs, its acquisition star saturated the WATA image after the first frame, resulting in three pixels within the core being masked. WATA employs a pixel-by-pixel minimization algorithm where the flux-weighted center of the brightest $3\times3$ pixel box is shifted to the center of the field. Normally, this centering adjustment occurs within 5 iterations. If pixels containing the acquisition star's flux are masked, the centroid is shifted.

For the SN\,2025ogs target acquisition, 12 centroiding iterations were required, resulting in a maneuver of $\Delta$V2$=-0.076448$" and $\Delta$V3$=0.053864$". The original blind pointing was accurate, so this shift applied during acquisition resulted in an incorrect adjustment of the pointing before slew to the target. The TACONFIRM image shows the center of the acquisition star PSF was displaced by -0.773 and 0.005 pixels in the \texttt{SCI\_X} and \texttt{SCI\_Y} directions before slew to the target. This means that a positive movement in $x$ would be needed to center the target.

We found an additional difference between the requested coordinates in the Astronomer's Proposal Tool (APT)\footnote{https://jwst-docs.stsci.edu/jwst-astronomers-proposal-tool-overview\#gsc.tab=0} and the SN coordinates using the NIRCam WCS. In the APT, the requested coordinates of SN\,2025ogs were RA=10h00m27.8402s, Dec=+02$^{\circ}$13'31.41''. Using the NIRCam WCS, the SN was measured at RA=10h00m27.8411s, Dec=+02$^{\circ}$13'31.445''. Using the position angle of $\theta_{\text{ap}} = 246.81^{\circ}$, this introduces a shift of $-27$~mas in the \texttt{SCI\_X} direction. Combining these two shifts results in a total offset of $104$~mas in the $-$\texttt{SCI\_X}~direction, placing the center past the edge of the slit.

The pathloss model for NIRSpec S200A1 does not extend beyond the width of the slit, limiting possible source positions to $\pm100$~mas. Although STPSF can be used to model the pathloss beyond the edge of the slit, we chose not to use this as an extension because the two models disagree, both with amplitude and chromatic shape of the throughput.

The science frame coordinates used in the WATA image correspond with the science frame in \textit{JWST} Science Instrument Aperture Files (SIAF). The SIAF coordinates, in turn, have the opposite sign to the pipeline slit \texttt{source\_xpos} coordinates, indicating that we must use a positive value to indicate position when adjusting the Stage 2 Pipeline extraction parameters. When performing the optimal extraction, however, we use STPSF to generate the profiles. The STPSF documentation\footnote{https://stpsf.readthedocs.io/en/stable/api/stpsf.NIRSpec.html} states that its $+x$ direction corresponds to the \texttt{+SCI\_X} direction, meaning that for our extraction, we must generate PSFs centered at the $-100$~mas position in the slit.

There is a possible $\sim9$~mas of uncertainty introduced by the roll during the slew to the SN. This maneuver has a slew uncertainty of $\sim5$~mas. We then assume an uncertainty on the pointing given by $\sqrt{\sigma_\text{roll}^2+\sigma_\text{slew}^2}\sim10$~mas.

We assume that the SN sits at the edge of the slit because this position produced the smallest rescaling factor, $1.03\pm0.03$. To estimate uncertainty, we reduce the spectrum as if it were at the edge of the slit, and also as if it were 10~mas toward the center from the edge of the slit, our estimated $1\sigma$ uncertainty introduced while slewing between the acquisition star and SN\,2025ogs. We run both spectra through our MCMC to obtain posterior distributions at our estimated source position and at the ``uncertainty position" within the slit. We calculate $\Delta_i$, defined by the posterior median of the ``uncertainty position" spectrum minus that of the edge of slit spectrum for each parameter, $\theta_i$. For each sample in the chain, we then draw from a normal distribution,  $\delta_j\sim\mathcal{N}(0,1)$, and this value is used for all parameters within that sample to preserve any covariance. For all parameters but redshift, we assume symmetric uncertainty, obtaining the final samples as $\theta_{i,j,\text{final}}=\theta_{i,j\text{initial}}+\delta_j\Delta_i$.

An offset in the dispersion direction of the slit shifts the wavelength solution of the spectrum, changing the measured redshift of the object. As the source is moved outside of the slit, the centroid remains near the edge of the slit. The main peak will fall outside of the slit, but the inner wing will remain within the slit. The amplitude of the wing is generally higher closer to the center of the object, so edge of the slit will have the most light. This means that the apparent wavelength solution can not extend symmetrically to cover positions outside of the slit, making the redshift uncertainty asymmetric. To model this effect, we define $\delta_j=\max(\delta_j,0)$ for the redshift. We then take the median and 16--84 percentile bounds of the combined posteriors as the run results in Table~\ref{tab:mcmc}.

\clearpage
\bibliography{sn2025ogs}{}

@ARTICLE{1999Perlmutter,
       author = {{Perlmutter}, S. and {Aldering}, G. and {Goldhaber}, G. and {Knop}, R.~A. and {Nugent}, P. and {Castro}, P.~G. and {Deustua}, S. and {Fabbro}, S. and {Goobar}, A. and {Groom}, D.~E. and {Hook}, I.~M. and {Kim}, A.~G. and {Kim}, M.~Y. and {Lee}, J.~C. and {Nunes}, N.~J. and {Pain}, R. and {Pennypacker}, C.~R. and {Quimby}, R. and {Lidman}, C. and {Ellis}, R.~S. and {Irwin}, M. and {McMahon}, R.~G. and {Ruiz-Lapuente}, P. and {Walton}, N. and {Schaefer}, B. and {Boyle}, B.~J. and {Filippenko}, A.~V. and {Matheson}, T. and {Fruchter}, A.~S. and {Panagia}, N. and {Newberg}, H.~J.~M. and {Couch}, W.~J. and {Project}, The Supernova Cosmology},
        title = "{Measurements of {\ensuremath{\Omega}} and {\ensuremath{\Lambda}} from 42 High-Redshift Supernovae}",
      journal = {\apj},
         year = 1999,
        month = jun,
       volume = {517},
       number = {2},
        pages = {565-586},
          doi = {10.1086/307221},
archivePrefix = {arXiv},
       eprint = {astro-ph/9812133},
 primaryClass = {astro-ph},
       adsurl = {https://ui.adsabs.harvard.edu/abs/1999ApJ...517..565P}
}

@ARTICLE{1998Riess,
       author = {{Riess}, Adam G. and {Filippenko}, Alexei V. and {Challis}, Peter and {Clocchiatti}, Alejandro and {Diercks}, Alan and {Garnavich}, Peter M. and {Gilliland}, Ron L. and {Hogan}, Craig J. and {Jha}, Saurabh and {Kirshner}, Robert P. and {Leibundgut}, B. and {Phillips}, M.~M. and {Reiss}, David and {Schmidt}, Brian P. and {Schommer}, Robert A. and {Smith}, R. Chris and {Spyromilio}, J. and {Stubbs}, Christopher and {Suntzeff}, Nicholas B. and {Tonry}, John},
        title = "{Observational Evidence from Supernovae for an Accelerating Universe and a Cosmological Constant}",
      journal = {\aj},
         year = 1998,
        month = sep,
       volume = {116},
       number = {3},
        pages = {1009-1038},
          doi = {10.1086/300499},
archivePrefix = {arXiv},
       eprint = {astro-ph/9805201},
 primaryClass = {astro-ph},
       adsurl = {https://ui.adsabs.harvard.edu/abs/1998AJ....116.1009R}
}

@ARTICLE{2025Siebert,
       author = {{Siebert}, M.~R. and {Pierel}, J.~D.~R. and {Engesser}, M. and {Coulter}, D.~A. and {Decoursey}, C. and {Fox}, O.~D. and {Rest}, A. and {Chen}, W. and {Derkacy}, J.~M. and {Egami}, E. and {Foley}, R.~J. and {Jones}, D.~O. and {Koekemoer}, A.~M. and {Larison}, C. and {Leonard}, D.~C. and {Moriya}, T.~J. and {Quimby}, R.~M. and {Shukawa}, K. and {Strolger}, L.~G. and {Zenati}, Yossef},
        title = "{SN 2025ogs: A Spectroscopically-Normal Type Ia Supernova at z = 2 as a Benchmark for Redshift Evolution}",
      journal = {arXiv e-prints},
         year = 2025,
        month = dec,
          eid = {arXiv:2512.19783},
        pages = {arXiv:2512.19783},
          doi = {10.48550/arXiv.2512.19783},
archivePrefix = {arXiv},
       eprint = {2512.19783},
 primaryClass = {astro-ph.CO},
       adsurl = {https://ui.adsabs.harvard.edu/abs/2025arXiv251219783S},
}

@ARTICLE{1998Schlegel,
       author = {{Schlegel}, David J. and {Finkbeiner}, Douglas P. and {Davis}, Marc},
        title = "{Maps of Dust Infrared Emission for Use in Estimation of Reddening and Cosmic Microwave Background Radiation Foregrounds}",
      journal = {\apj},
         year = 1998,
        month = jun,
       volume = {500},
       number = {2},
        pages = {525-553},
          doi = {10.1086/305772},
archivePrefix = {arXiv},
       eprint = {astro-ph/9710327},
 primaryClass = {astro-ph},
       adsurl = {https://ui.adsabs.harvard.edu/abs/1998ApJ...500..525S}
}

@ARTICLE{1993Phillips,
       author = {{Phillips}, M.~M.},
        title = "{The Absolute Magnitudes of Type IA Supernovae}",
      journal = {\apjl},
         year = 1993,
        month = aug,
       volume = {413},
        pages = {L105},
          doi = {10.1086/186970},
       adsurl = {https://ui.adsabs.harvard.edu/abs/1993ApJ...413L.105P}
}

@ARTICLE{1998Tripp,
       author = {{Tripp}, Robert},
        title = "{A two-parameter luminosity correction for Type IA supernovae}",
      journal = {\aap},
         year = 1998,
        month = mar,
       volume = {331},
        pages = {815-820},
       adsurl = {https://ui.adsabs.harvard.edu/abs/1998A&A...331..815T}
}

@ARTICLE{1995Nugent,
       author = {{Nugent}, Peter and {Phillips}, Mark and {Baron}, E. and {Branch}, David and {Hauschildt}, Peter},
        title = "{Evidence for a Spectroscopic Sequence among Type 1a Supernovae}",
      journal = {\apjl},
         year = 1995,
        month = dec,
       volume = {455},
        pages = {L147},
          doi = {10.1086/309846},
archivePrefix = {arXiv},
       eprint = {astro-ph/9510004},
 primaryClass = {astro-ph},
       adsurl = {https://ui.adsabs.harvard.edu/abs/1995ApJ...455L.147N}
}

@TECHREPORT{2017Hilbert,
       author = {{Hilbert}, Bryan and {Stansberry}, John},
        title = "{NIRCam Filter, Weak Lens and Coronagraphic Throughputs}",
  institution = {STScI},
         year = 2017,
       number = {Technical Report JWST-STScI-005030},
 howpublished = {Technical Report JWST-STScI-005030},
       adsurl = {https://ui.adsabs.harvard.edu/abs/2017jwst.rept.5030H}
}

@ARTICLE{2009Nugent,
       author = {{Nugent}, Peter and {Sullivan}, Mark and {Howell}, D. Andrew},
        title = "{2 New Supernova Discoveries/Classifications}",
      journal = {The Astronomer's Telegram},
         year = 2009,
        month = oct,
       volume = {2255},
        pages = {1},
       adsurl = {https://ui.adsabs.harvard.edu/abs/2009ATel.2255....1N}
}

@ARTICLE{2025Shuntov,
       author = {{Shuntov}, Marko and {Akins}, Hollis B. and {Paquereau}, Louise and {Casey}, Caitlin M. and {Ilbert}, Olivier and {Arango-Toro}, Rafael C. and {McCracken}, Henry Joy and {Franco}, Maximilien and {Harish}, Santosh and {Kartaltepe}, Jeyhan S. and {Koekemoer}, Anton M. and {Yang}, Lilan and {Huertas-Company}, Marc and {Berman}, Edward M. and {McCleary}, Jacqueline E. and {Toft}, Sune and {Gavazzi}, Rapha{\"e}l and {Achenbach}, Mark J. and {Bertin}, Emmanuel and {Brinch}, Malte and {Champagne}, Jackie and {Chartab}, Nima and {Drakos}, Nicole E. and {Egami}, Eiichi and {Endsley}, Ryan and {Faisst}, Andreas L. and {Fan}, Xiaohui and {Flayhart}, Carter and {Hartley}, William G. and {Hatamnia}, Hossein and {Gozaliasl}, Ghassem and {Gentile}, Fabrizio and {Jermann}, Iris and {Jin}, Shuowen and {Kakiichi}, Koki and {Khostovan}, Ali Ahmad and {K{\"u}mmel}, Martin and {Laigle}, Clotilde and {Laishram}, Ronaldo and {Lambrides}, Erini and {Liu}, Daizhong and {Lyu}, Jianwei and {Magdis}, Georgios and {Mobasher}, Bahram and {Moutard}, Thibaud and {Renzini}, Alvio and {Rich}, R. Michael and {Sanders}, David B. and {Sattari}, Zahra and {Robertson}, Brant E. and {Schefer}, Marc and {Scognamiglio}, Diana and {Scoville}, Nick and {Silverman}, John D. and {Taamoli}, Sina and {Trakhtenbrot}, Benny and {Valentino}, Francesco and {Wang}, Feige and {Weaver}, John R. and {Yang}, Jinyi},
        title = "{COSMOS2025: The COSMOS-Web galaxy catalog of photometry, morphology, redshifts, and physical parameters from JWST, HST, and ground-based imaging}",
      journal = {\aap},
         year = 2025,
        month = dec,
       volume = {704},
          eid = {A339},
        pages = {A339},
          doi = {10.1051/0004-6361/202555799},
archivePrefix = {arXiv},
       eprint = {2506.03243},
 primaryClass = {astro-ph.GA},
       adsurl = {https://ui.adsabs.harvard.edu/abs/2025A&A...704A.339S}
}

@ARTICLE{2006Branch,
       author = {{Branch}, David and {Dang}, Leeann Chau and {Hall}, Nicholas and {Ketchum}, Wesley and {Melakayil}, Mercy and {Parrent}, Jerod and {Troxel}, M.~A. and {Casebeer}, D. and {Jeffery}, David J. and {Baron}, E.},
        title = "{Comparative Direct Analysis of Type Ia Supernova Spectra. II. Maximum Light}",
      journal = {\pasp},
         year = 2006,
        month = apr,
       volume = {118},
       number = {842},
        pages = {560-571},
          doi = {10.1086/502778},
archivePrefix = {arXiv},
       eprint = {astro-ph/0601048},
 primaryClass = {astro-ph},
       adsurl = {https://ui.adsabs.harvard.edu/abs/2006PASP..118..560B}
}

@ARTICLE{Truong2026,
       author = {{Truong}, Jannik and {Aldering}, Greg and {Perlmutter}, Saul and {Rubin}, David and {Schlegel}, David},
        title = "{Testing {\ensuremath{\Lambda}}CDM versus Dynamical Dark Energy in 1 Yr: A DESI Spectroscopic Follow-up Program for Rubin Supernovae}",
      journal = {\apj},
         year = 2026,
        month = oct,
       volume = {1009},
       number = {2},
          eid = {242},
        pages = {242},
          doi = {10.3847/1538-4357/ae9a98},
archivePrefix = {arXiv},
       eprint = {2604.18859},
 primaryClass = {astro-ph.CO},
       adsurl = {https://scixplorer.org/abs/2026ApJ..1009..242T}
}

@ARTICLE{2022Gordon,
       author = {{Gordon}, Karl D. and {Bohlin}, Ralph and {Sloan}, G.~C. and {Rieke}, George and {Volk}, Kevin and {Boyer}, Martha and {Muzerolle}, James and {Schlawin}, Everett and {Deustua}, Susana E. and {Hines}, Dean C. and et al.},
        title = "{The James Webb Space Telescope Absolute Flux Calibration. I. Program Design and Calibrator Stars}",
      journal = {\aj},
         year = 2022,
        month = jun,
       volume = {163},
       number = {6},
          eid = {267},
        pages = {267},
          doi = {10.3847/1538-3881/ac66dc},
archivePrefix = {arXiv},
       eprint = {2204.06500},
 primaryClass = {astro-ph.IM},
       adsurl = {https://scixplorer.org/abs/2022AJ....163..267G}
}

@ARTICLE{2014Skelton,
       author = {{Skelton}, Rosalind E. and {Whitaker}, Katherine E. and {Momcheva}, Ivelina G. and {Brammer}, Gabriel B. and {van Dokkum}, Pieter G. and {Labb{\'e}}, Ivo and {Franx}, Marijn and {van der Wel}, Arjen and {Bezanson}, Rachel and {Da Cunha}, Elisabete and {Fumagalli}, Mattia and {F{\"o}rster Schreiber}, Natascha and {Kriek}, Mariska and {Leja}, Joel and {Lundgren}, Britt F. and {Magee}, Daniel and {Marchesini}, Danilo and {Maseda}, Michael V. and {Nelson}, Erica J. and {Oesch}, Pascal and {Pacifici}, Camilla and {Patel}, Shannon G. and {Price}, Sedona and {Rix}, Hans-Walter and {Tal}, Tomer and {Wake}, David A. and {Wuyts}, Stijn},
        title = "{3D-HST WFC3-selected Photometric Catalogs in the Five CANDELS/3D-HST Fields: Photometry, Photometric Redshifts, and Stellar Masses}",
      journal = {\apjs},
         year = 2014,
        month = oct,
       volume = {214},
       number = {2},
          eid = {24},
        pages = {24},
          doi = {10.1088/0067-0049/214/2/24},
archivePrefix = {arXiv},
       eprint = {1403.3689},
 primaryClass = {astro-ph.GA},
       adsurl = {https://ui.adsabs.harvard.edu/abs/2014ApJS..214...24S}
}

@ARTICLE{2016Momcheva,
       author = {{Momcheva}, Ivelina G. and {Brammer}, Gabriel B. and {van Dokkum}, Pieter G. and {Skelton}, Rosalind E. and {Whitaker}, Katherine E. and {Nelson}, Erica J. and {Fumagalli}, Mattia and {Maseda}, Michael V. and {Leja}, Joel and {Franx}, Marijn and {Rix}, Hans-Walter and {Bezanson}, Rachel and {Da Cunha}, Elisabete and {Dickey}, Claire and {F{\"o}rster Schreiber}, Natascha M. and {Illingworth}, Garth and {Kriek}, Mariska and {Labb{\'e}}, Ivo and {Ulf Lange}, Johannes and {Lundgren}, Britt F. and {Magee}, Daniel and {Marchesini}, Danilo and {Oesch}, Pascal and {Pacifici}, Camilla and {Patel}, Shannon G. and {Price}, Sedona and {Tal}, Tomer and {Wake}, David A. and {van der Wel}, Arjen and {Wuyts}, Stijn},
        title = "{The 3D-HST Survey: Hubble Space Telescope WFC3/G141 Grism Spectra, Redshifts, and Emission Line Measurements for \raisebox{-0.5ex}\textasciitilde 100,000 Galaxies}",
      journal = {\apjs},
         year = 2016,
        month = aug,
       volume = {225},
       number = {2},
          eid = {27},
        pages = {27},
          doi = {10.3847/0067-0049/225/2/27},
archivePrefix = {arXiv},
       eprint = {1510.02106},
 primaryClass = {astro-ph.GA},
       adsurl = {https://ui.adsabs.harvard.edu/abs/2016ApJS..225...27M}
}

@INPROCEEDINGS{2014Perrin,
       author = {{Perrin}, Marshall D. and {Sivaramakrishnan}, Anand and {Lajoie}, Charles-Philippe and {Elliott}, Erin and {Pueyo}, Laurent and {Ravindranath}, Swara and {Albert}, Lo{\"\i}c.},
        title = "{Updated point spread function simulations for JWST with WebbPSF}",
    booktitle = {Space Telescopes and Instrumentation 2014: Optical, Infrared, and Millimeter Wave},
         year = 2014,
       editor = {{Oschmann}, Jr., Jacobus M. and {Clampin}, Mark and {Fazio}, Giovanni G. and {MacEwen}, Howard A.},
       series = {Society of Photo-Optical Instrumentation Engineers (SPIE) Conference Series},
       volume = {9143},
        month = aug,
          eid = {91433X},
        pages = {91433X},
          doi = {10.1117/12.2056689},
       adsurl = {https://ui.adsabs.harvard.edu/abs/2014SPIE.9143E..3XP}
}

@ARTICLE{2012Brammer,
       author = {{Brammer}, Gabriel B. and {van Dokkum}, Pieter G. and {Franx}, Marijn and {Fumagalli}, Mattia and {Patel}, Shannon and {Rix}, Hans-Walter and {Skelton}, Rosalind E. and {Kriek}, Mariska and {Nelson}, Erica and {Schmidt}, Kasper B. and {Bezanson}, Rachel and {da Cunha}, Elisabete and {Erb}, Dawn K. and {Fan}, Xiaohui and {F{\"o}rster Schreiber}, Natascha and {Illingworth}, Garth D. and {Labb{\'e}}, Ivo and {Leja}, Joel and {Lundgren}, Britt and {Magee}, Dan and {Marchesini}, Danilo and {McCarthy}, Patrick and {Momcheva}, Ivelina and {Muzzin}, Adam and {Quadri}, Ryan and {Steidel}, Charles C. and {Tal}, Tomer and {Wake}, David and {Whitaker}, Katherine E. and {Williams}, Anna},
        title = "{3D-HST: A Wide-field Grism Spectroscopic Survey with the Hubble Space Telescope}",
      journal = {\apjs},
         year = 2012,
        month = jun,
       volume = {200},
       number = {2},
          eid = {13},
        pages = {13},
          doi = {10.1088/0067-0049/200/2/13},
archivePrefix = {arXiv},
       eprint = {1204.2829},
 primaryClass = {astro-ph.CO},
       adsurl = {https://ui.adsabs.harvard.edu/abs/2012ApJS..200...13B}
}

@ARTICLE{1986Horne,
       author = {{Horne}, K.},
        title = "{An optimal extraction algorithm for CCD spectroscopy.}",
      journal = {\pasp},
         year = 1986,
        month = jun,
       volume = {98},
        pages = {609-617},
          doi = {10.1086/131801},
       adsurl = {https://ui.adsabs.harvard.edu/abs/1986PASP...98..609H}
}

@software{2025Law,
       author = {{Law}, David and {Diaz}, Rosa and {Sosey}, Megan and {Clarke}, Melanie and {Coe}, Dan and {Cooper}, Rachel and {Cracraft}, Misty and {Glidic}, Kayli and {Gough}, Michael and {Hayes}, Christian and {Henry}, Alaina and {Hilbert}, Bryan and {Karatay}, Hatice and {LaMassa}, Stephanie and {Larson}, Kirsten and {Manjavacas}, Elena and {Muzerolle}, James and {Nickson}, Bryony and {Nikolov}, Nikolay and {Sunnquist}, Ben and {Wong}, Ian and {Zeidler}, Peter},
        title = "{JWST Pipeline Notebooks}",
         year = 2025,
        month = jun,
          eid = {10.5281/zenodo.15571377},
          doi = {10.5281/zenodo.15571377},
      version = {1.1.0},
    publisher = {Zenodo},
       adsurl = {https://ui.adsabs.harvard.edu/abs/2025zndo..15571377L}
}

@ARTICLE{2026Hoyt,
       author = {{Hoyt}, Taylor J. and {Rubin}, David and {Aldering}, Greg and {Perlmutter}, Saul and {Cuceu}, Andrei and {Gupta}, Ravi},
        title = "{Union3.1: Reducing Systematics in Supernova Cosmology with Self-consistent Measurements of Host Galaxy Properties for 2000 Type Ia Supernovae}",
      journal = {arXiv e-prints},
         year = 2026,
        month = jan,
          eid = {arXiv:2601.19424},
        pages = {arXiv:2601.19424},
          doi = {10.48550/arXiv.2601.19424},
archivePrefix = {arXiv},
       eprint = {2601.19424},
 primaryClass = {astro-ph.CO},
       adsurl = {https://ui.adsabs.harvard.edu/abs/2026arXiv260119424H}
}

@ARTICLE{2026Rubin,
       author = {{Rubin}, David and {Hoyt}, Taylor and {Aldering}, Greg and {Perlmutter}, Saul},
        title = "{Banana Split: Improved Cosmological Constraints with Two Light-Curve-Shape and Color Populations Using Union3.1+UNITY1.8}",
      journal = {arXiv e-prints},
         year = 2026,
        month = jan,
          eid = {arXiv:2601.19854},
        pages = {arXiv:2601.19854},
          doi = {10.48550/arXiv.2601.19854},
archivePrefix = {arXiv},
       eprint = {2601.19854},
 primaryClass = {astro-ph.CO},
       adsurl = {https://ui.adsabs.harvard.edu/abs/2026arXiv260119854R}
}

@ARTICLE{2026Popovic,
       author = {{Popovic}, B. and {Shah}, P. and {Kenworthy}, W.~D. and {Kessler}, R. and {Davis}, T.~M. and {Goobar}, A. and {Scolnic}, D. and {Vincenzi}, M. and {Wiseman}, P. and {Chen}, R. and {Charleton}, E. and {Acevedo}, M. and {Armstrong}, P. and {Boyd}, B.~M. and {Brout}, D. and {Camilleri}, R. and {Frieman}, J. and {Galbany}, L. and {Grayling}, M. and {Kelsey}, L. and {Rose}, B. and {S{\'a}nchez}, B. and {Lee}, J. and {M{\"o}ller}, A. and {Smith}, M. and {Sullivan}, M. and {Shiamtanis}, N. and {Alarcon}, A. and {Allam}, S.~S. and {Andrade-Oliveira}, F. and {Avila}, S. and {Bacon}, D. and {Blazek}, J. and {Bocquet}, S. and {Brooks}, D. and {Burke}, D.~L. and {Carnero Rosell}, A. and {Carretero}, J. and {Cawthon}, R. and {da Costa}, L.~N. and {da Silva Pereira}, M.~E. and {Diehl}, H.~T. and {Dodelson}, S. and {Doel}, P. and {Everett}, S. and {Frohmaier}, C. and {Garc{\'\i}a-Bellido}, J. and {Gruen}, D. and {Gutierrez}, G. and {Herner}, K. and {Hinton}, S.~R. and {Hollowood}, D.~L. and {Honscheid}, K. and {Huterer}, D. and {James}, D.~J. and {Jeffrey}, N. and {Kuehn}, K. and {Lahav}, O. and {Lee}, S. and {Lidman}, C. and {Marshall}, J.~L. and {Mena-Fern{\'a}ndez}, J. and {Menanteau}, F. and {Miquel}, R. and {Muir}, J. and {Myles}, J. and {Ogando}, R.~L.~C. and {Paterno}, M. and {Plazas Malag{\'o}n}, A.~A. and {Porredon}, A. and {Prat}, J. and {Nichol}, R.~C. and {Romer}, A.~K. and {Roodman}, A. and {Sanchez}, E. and {Sanchez Cid}, D. and {Sevilla-Noarbe}, I. and {Suchyta}, E. and {Swanson}, M.~E.~C. and {To}, C. and {Tucker}, D.~L. and {Walker}, A.~R. and {Weaverdyck}, N. and {Aguena}, M.},
        title = "{The Dark Energy Survey Supernova Program: A Reanalysis Of Cosmology Results And Evidence For Evolving Dark Energy With An Updated Type Ia Supernova Calibration}",
      journal = {\mnras},
         year = 2026,
        month = apr,
          doi = {10.1093/mnras/stag632},
archivePrefix = {arXiv},
       eprint = {2511.07517},
 primaryClass = {astro-ph.CO},
       adsurl = {https://ui.adsabs.harvard.edu/abs/2026MNRAS.tmp..650P}
}

@ARTICLE{2015Fakhouri,
       author = {{Fakhouri}, H.~K. and {Boone}, K. and {Aldering}, G. and {Antilogus}, P. and {Aragon}, C. and {Bailey}, S. and {Baltay}, C. and {Barbary}, K. and {Baugh}, D. and {Bongard}, S. and {Buton}, C. and {Chen}, J. and {Childress}, M. and {Chotard}, N. and {Copin}, Y. and {Fagrelius}, P. and {Feindt}, U. and {Fleury}, M. and {Fouchez}, D. and {Gangler}, E. and {Hayden}, B. and {Kim}, A.~G. and {Kowalski}, M. and {Leget}, P.-F. and {Lombardo}, S. and {Nordin}, J. and {Pain}, R. and {Pecontal}, E. and {Pereira}, R. and {Perlmutter}, S. and {Rabinowitz}, D. and {Ren}, J. and {Rigault}, M. and {Rubin}, D. and {Runge}, K. and {Saunders}, C. and {Scalzo}, R. and {Smadja}, G. and {Sofiatti}, C. and {Strovink}, M. and {Suzuki}, N. and {Tao}, C. and {Thomas}, R.~C. and {Weaver}, B.~A. and {Nearby Supernova Factory}, The},
        title = "{Improving Cosmological Distance Measurements Using Twin Type Ia Supernovae}",
      journal = {\apj},
         year = 2015,
        month = dec,
       volume = {815},
       number = {1},
          eid = {58},
        pages = {58},
          doi = {10.1088/0004-637X/815/1/58},
archivePrefix = {arXiv},
       eprint = {1511.01102},
 primaryClass = {astro-ph.CO},
       adsurl = {https://ui.adsabs.harvard.edu/abs/2015ApJ...815...58F}
}

@ARTICLE{1996Riess,
       author = {{Riess}, Adam G. and {Press}, William H. and {Kirshner}, Robert P.},
        title = "{A Precise Distance Indicator: Type IA Supernova Multicolor Light-Curve Shapes}",
      journal = {\apj},
         year = 1996,
        month = dec,
       volume = {473},
        pages = {88},
          doi = {10.1086/178129},
archivePrefix = {arXiv},
       eprint = {astro-ph/9604143},
 primaryClass = {astro-ph},
       adsurl = {https://ui.adsabs.harvard.edu/abs/1996ApJ...473...88R}
}

@ARTICLE{2021Kenworthy,
       author = {{Kenworthy}, W.~D. and {Jones}, D.~O. and {Dai}, M. and {Kessler}, R. and {Scolnic}, D. and {Brout}, D. and {Siebert}, M.~R. and {Pierel}, J.~D.~R. and {Dettman}, K.~G. and {Dimitriadis}, G. and {Foley}, R.~J. and {Jha}, S.~W. and {Pan}, Y.-C. and {Riess}, A. and {Rodney}, S. and {Rojas-Bravo}, C.},
        title = "{SALT3: An Improved Type Ia Supernova Model for Measuring Cosmic Distances}",
      journal = {\apj},
         year = 2021,
        month = dec,
       volume = {923},
       number = {2},
          eid = {265},
        pages = {265},
          doi = {10.3847/1538-4357/ac30d8},
archivePrefix = {arXiv},
       eprint = {2104.07795},
 primaryClass = {astro-ph.CO},
       adsurl = {https://ui.adsabs.harvard.edu/abs/2021ApJ...923..265K}
}

@ARTICLE{2007Guy,
       author = {{Guy}, J. and {Astier}, P. and {Baumont}, S. and {Hardin}, D. and {Pain}, R. and {Regnault}, N. and {Basa}, S. and {Carlberg}, R.~G. and {Conley}, A. and {Fabbro}, S. and {Fouchez}, D. and {Hook}, I.~M. and {Howell}, D.~A. and {Perrett}, K. and {Pritchet}, C.~J. and {Rich}, J. and {Sullivan}, M. and {Antilogus}, P. and {Aubourg}, E. and {Bazin}, G. and {Bronder}, J. and {Filiol}, M. and {Palanque-Delabrouille}, N. and {Ripoche}, P. and {Ruhlmann-Kleider}, V.},
        title = "{SALT2: using distant supernovae to improve the use of type Ia supernovae as distance indicators}",
      journal = {\aap},
         year = 2007,
        month = apr,
       volume = {466},
       number = {1},
        pages = {11-21},
          doi = {10.1051/0004-6361:20066930},
archivePrefix = {arXiv},
       eprint = {astro-ph/0701828},
 primaryClass = {astro-ph},
       adsurl = {https://ui.adsabs.harvard.edu/abs/2007A&A...466...11G}
}

@ARTICLE{2021BooneII,
       author = {{Boone}, K. and {Aldering}, G. and {Antilogus}, P. and {Aragon}, C. and {Bailey}, S. and {Baltay}, C. and {Bongard}, S. and {Buton}, C. and {Copin}, Y. and {Dixon}, S. and {Fouchez}, D. and {Gangler}, E. and {Gupta}, R. and {Hayden}, B. and {Hillebrandt}, W. and {Kim}, A.~G. and {Kowalski}, M. and {K{\"u}sters}, D. and {L{\'e}get}, P.-F. and {Mondon}, F. and {Nordin}, J. and {Pain}, R. and {Pecontal}, E. and {Pereira}, R. and {Perlmutter}, S. and {Ponder}, K.~A. and {Rabinowitz}, D. and {Rigault}, M. and {Rubin}, D. and {Runge}, K. and {Saunders}, C. and {Smadja}, G. and {Suzuki}, N. and {Tao}, C. and {Taubenberger}, S. and {Thomas}, R.~C. and {Vincenzi}, M.},
        title = "{The Twins Embedding of Type Ia Supernovae. II. Improving Cosmological Distance Estimates}",
      journal = {\apj},
         year = 2021,
        month = may,
       volume = {912},
       number = {1},
          eid = {71},
        pages = {71},
          doi = {10.3847/1538-4357/abec3b},
archivePrefix = {arXiv},
       eprint = {2105.02204},
 primaryClass = {astro-ph.CO},
       adsurl = {https://ui.adsabs.harvard.edu/abs/2021ApJ...912...71B}
}

@ARTICLE{2021BooneI,
       author = {{Boone}, K. and {Aldering}, G. and {Antilogus}, P. and {Aragon}, C. and {Bailey}, S. and {Baltay}, C. and {Bongard}, S. and {Buton}, C. and {Copin}, Y. and {Dixon}, S. and {Fouchez}, D. and {Gangler}, E. and {Gupta}, R. and {Hayden}, B. and {Hillebrandt}, W. and {Kim}, A.~G. and {Kowalski}, M. and {K{\"u}sters}, D. and {L{\'e}get}, P.-F. and {Mondon}, F. and {Nordin}, J. and {Pain}, R. and {Pecontal}, E. and {Pereira}, R. and {Perlmutter}, S. and {Ponder}, K.~A. and {Rabinowitz}, D. and {Rigault}, M. and {Rubin}, D. and {Runge}, K. and {Saunders}, C. and {Smadja}, G. and {Suzuki}, N. and {Tao}, C. and {Taubenberger}, S. and {Thomas}, R.~C. and {Vincenzi}, M.},
        title = "{The Twins Embedding of Type Ia Supernovae. I. The Diversity of Spectra at Maximum Light}",
      journal = {\apj},
         year = 2021,
        month = may,
       volume = {912},
       number = {1},
          eid = {70},
        pages = {70},
          doi = {10.3847/1538-4357/abec3c},
archivePrefix = {arXiv},
       eprint = {2105.02676},
 primaryClass = {astro-ph.CO},
       adsurl = {https://ui.adsabs.harvard.edu/abs/2021ApJ...912...70B}
}

@ARTICLE{2011Nordin,
       author = {{Nordin}, J. and {{\"O}stman}, L. and {Goobar}, A. and {Balland}, C. and {Lampeitl}, H. and {Nichol}, R.~C. and {Sako}, M. and {Schneider}, D.~P. and {Smith}, M. and {Sollerman}, J. and {Wheeler}, J.~C.},
        title = "{Evidence for a Correlation Between the Si II {\ensuremath{\lambda}}4000 Width and Type Ia Supernova Color}",
      journal = {\apj},
         year = 2011,
        month = jun,
       volume = {734},
       number = {1},
          eid = {42},
        pages = {42},
          doi = {10.1088/0004-637X/734/1/42},
archivePrefix = {arXiv},
       eprint = {1012.4430},
 primaryClass = {astro-ph.CO},
       adsurl = {https://ui.adsabs.harvard.edu/abs/2011ApJ...734...42N}
}

@ARTICLE{2010Sullivan,
       author = {{Sullivan}, M. and {Conley}, A. and {Howell}, D.~A. and {Neill}, J.~D. and {Astier}, P. and {Balland}, C. and {Basa}, S. and {Carlberg}, R.~G. and {Fouchez}, D. and {Guy}, J. and {Hardin}, D. and {Hook}, I.~M. and {Pain}, R. and {Palanque-Delabrouille}, N. and {Perrett}, K.~M. and {Pritchet}, C.~J. and {Regnault}, N. and {Rich}, J. and {Ruhlmann-Kleider}, V. and {Baumont}, S. and {Hsiao}, E. and {Kronborg}, T. and {Lidman}, C. and {Perlmutter}, S. and {Walker}, E.~S.},
        title = "{The dependence of Type Ia Supernovae luminosities on their host galaxies}",
      journal = {\mnras},
         year = 2010,
        month = aug,
       volume = {406},
       number = {2},
        pages = {782-802},
          doi = {10.1111/j.1365-2966.2010.16731.x},
archivePrefix = {arXiv},
       eprint = {1003.5119},
 primaryClass = {astro-ph.CO},
       adsurl = {https://ui.adsabs.harvard.edu/abs/2010MNRAS.406..782S}
}

@ARTICLE{2010Jonsson,
       author = {{J{\"o}nsson}, J. and {Sullivan}, M. and {Hook}, I. and {Basa}, S. and {Carlberg}, R. and {Conley}, A. and {Fouchez}, D. and {Howell}, D.~A. and {Perrett}, K. and {Pritchet}, C.},
        title = "{Constraining dark matter halo properties using lensed Supernova Legacy Survey supernovae}",
      journal = {\mnras},
         year = 2010,
        month = jun,
       volume = {405},
       number = {1},
        pages = {535-544},
          doi = {10.1111/j.1365-2966.2010.16467.x},
archivePrefix = {arXiv},
       eprint = {1002.1374},
 primaryClass = {astro-ph.CO},
       adsurl = {https://ui.adsabs.harvard.edu/abs/2010MNRAS.405..535J}
}

@ARTICLE{1994Odonnell,
       author = {{O'Donnell}, James E.},
        title = "{R v-dependent Optical and Near-Ultraviolet Extinction}",
      journal = {\apj},
         year = 1994,
        month = feb,
       volume = {422},
        pages = {158},
          doi = {10.1086/173713},
       adsurl = {https://ui.adsabs.harvard.edu/abs/1994ApJ...422..158O}
}

@ARTICLE{2025Ganot,
       author = {{Ganot}, C. and {Copin}, Y. and {Rigault}, M. and {Dimitriadis}, G. and {Goobar}, A. and {Maguire}, K. and {Nordin}, J. and {Smith}, M. and {Aldering}, G. and {Barjou-Delayre}, C. and {Betoule}, M. and {Bloom}, J.~S. and {Burgaz}, U. and {Galbany}, L. and {Ginolin}, M. and {Graham}, M. and {Hale}, D. and {Johansson}, J. and {Kasliwal}, M.~M. and {Kim}, Y.-L. and {Masci}, F.~J. and {M{\"u}ller-Bravo}, T.~E. and {Perlmutter}, S. and {Popovic}, B. and {Purdum}, J.~N. and {Rusholme}, B. and {Sollerman}, J. and {Terwel}, J.~H. and {Townsend}, A.},
        title = "{ZTF-SEDm Type Ia supernova sample for Twins Embedding spectrophotometric standardisation}",
      journal = {arXiv e-prints},
         year = 2025,
        month = dec,
          eid = {arXiv:2512.07696},
        pages = {arXiv:2512.07696},
          doi = {10.48550/arXiv.2512.07696},
archivePrefix = {arXiv},
       eprint = {2512.07696},
 primaryClass = {astro-ph.CO},
       adsurl = {https://ui.adsabs.harvard.edu/abs/2025arXiv251207696G}
}

@misc{jdox_nirspec_fixed_slits,
    author       = {{JWST User Documentation}},
    title        = {{NIRSpec Fixed Slits}},
    howpublished = {\url{https://jwst-docs.stsci.edu/jwst-near-infrared-spectrograph/nirspec-instrumentation/nirspec-fixed-slits}},
    year         = {2016},
    note         = {Accessed: 2026-07-21}
}

@ARTICLE{2026Scognamiglio,
       author = {{Scognamiglio}, Diana and {Leroy}, Gavin and {Harvey}, David and {Massey}, Richard and {Rhodes}, Jason and {Akins}, Hollis B. and {Brinch}, Malte and {Berman}, Edward and {Casey}, Caitlin M. and {Drakos}, Nicole E. and {Faisst}, Andreas L. and {Franco}, Maximilien and {Fung}, Leo W.~H. and {Gozaliasl}, Ghassem and {He}, Qiuhan and {Hatamnia}, Hossein and {Huff}, Eric and {Hogg}, Natalie B. and {Ilbert}, Olivier and {Kartaltepe}, Jeyhan S. and {Koekemoer}, Anton M. and {Jin}, Shouwen and {Lambrides}, Erini and {Leauthaud}, Alexie and {Lentz}, Zane D. and {Liu}, Daizhong and {Mahler}, Guillaume and {Maraston}, Claudia and {Martin}, Crystal L. and {McCleary}, Jacqueline and {Nightingale}, James and {Mobasher}, Bahram and {Paquereau}, Louise and {Pires}, Sandrine and {Robertson}, Brant E. and {Sanders}, David B. and {Scarlata}, Claudia and {Shuntov}, Marko and {Toni}, Greta and {von Wietersheim-Kramsta}, Maximilian and {Weaver}, John R.},
        title = "{An ultra-high-resolution map of (dark) matter}",
      journal = {Nature Astronomy},
         year = 2026,
        month = apr,
       volume = {10},
        pages = {573-582},
          doi = {10.1038/s41550-025-02763-9},
archivePrefix = {arXiv},
       eprint = {2601.17239},
 primaryClass = {astro-ph.CO},
       adsurl = {https://ui.adsabs.harvard.edu/abs/2026NatAs..10..573S}
}

@ARTICLE{2025Abdul,
       author = {{Abdul Karim}, M. and {Aguilar}, J. and {Ahlen}, S. and {Alam}, S. and {Allen}, L. and {Allende Prieto}, C. and {Alves}, O. and {Anand}, A. and {Andrade}, U. and {Armengaud}, E. and {Aviles}, A. and {Bailey}, S. and {Baltay}, C. and {Bansal}, P. and {Bault}, A. and {Behera}, J. and {BenZvi}, S. and {Bianchi}, D. and {Blake}, C. and {Brieden}, S. and {Brodzeller}, A. and {Brooks}, D. and {Buckley-Geer}, E. and {Burtin}, E. and {Calderon}, R. and {Canning}, R. and {Rosell}, A. Carnero and {Carrilho}, P. and {Casas}, L. and {Castander}, F.~J. and {Charles}, M. and {Chaussidon}, E. and {Chaves-Montero}, J. and {Chebat}, D. and {Chen}, X. and {Claybaugh}, T. and {Cole}, S. and {Cooper}, A.~P. and {Cuceu}, A. and {Dawson}, K.~S. and {de la Macorra}, A. and {de Mattia}, A. and {Deiosso}, N. and {Della Costa}, J. and {Demina}, R. and {Dey}, A. and {Dey}, B. and {Ding}, Z. and {Doel}, P. and {Edelstein}, J. and {Eisenstein}, D.~J. and {Elbers}, W. and {Fagrelius}, P. and {Fanning}, K. and {Fern{\'a}ndez-Garc{\'\i}a}, E. and {Ferraro}, S. and {Font-Ribera}, A. and {Forero-Romero}, J.~E. and {Frenk}, C.~S. and {Garcia-Quintero}, C. and {Garrison}, L.~H. and {Gazta{\~n}aga}, E. and {Gil-Mar{\'\i}n}, H. and {Gontcho A Gontcho}, S. and {Gonzalez}, D. and {Gonzalez-Morales}, A.~X. and {Gordon}, C. and {Green}, D. and {Gutierrez}, G. and {Guy}, J. and {Hadzhiyska}, B. and {Hahn}, C. and {He}, S. and {Herbold}, M. and {Herrera-Alcantar}, H.~K. and {Ho}, M.-F. and {Honscheid}, K. and {Howlett}, C. and {Huterer}, D. and {Ishak}, M. and {Juneau}, S. and {Kamble}, N.~V. and {Kara{\c{c}}ayl{\i}}, N.~G. and {Kehoe}, R. and {Kent}, S. and {Kim}, A.~G. and {Kirkby}, D. and {Kisner}, T. and {Koposov}, S.~E. and {Kremin}, A. and {Krolewski}, A. and {Lahav}, O. and {Lamman}, C. and {Landriau}, M. and {Lang}, D. and {Lasker}, J. and {Le Goff}, J.~M. and {Le Guillou}, L. and {Leauthaud}, A. and {Levi}, M.~E. and {Li}, Q. and {Li}, T.~S. and {Lodha}, K. and {Lokken}, M. and {Lozano-Rodr{\'\i}guez}, F. and {Magneville}, C. and {Manera}, M. and {Martini}, P. and {Matthewson}, W.~L. and {Meisner}, A. and {Mena-Fern{\'a}ndez}, J. and {Menegas}, A. and {Mergulh{\~a}o}, T. and {Miquel}, R. and {Moustakas}, J. and {Mu{\~n}oz-Guti{\'e}rrez}, A. and {Mu{\~n}oz-Santos}, D. and {Myers}, A.~D. and {Nadathur}, S. and {Naidoo}, K. and {Napolitano}, L. and {Newman}, J.~A. and {Niz}, G. and {Noriega}, H.~E. and {Paillas}, E. and {Palanque-Delabrouille}, N. and {Pan}, J. and {Peacock}, J.~A. and {Pellejero Ibanez}, M. and {Percival}, W.~J. and {P{\'e}rez-Fern{\'a}ndez}, A. and {P{\'e}rez-R{\`a}fols}, I. and {Pieri}, M.~M. and {Poppett}, C. and {Prada}, F. and {Rabinowitz}, D. and {Raichoor}, A. and {Ram{\'\i}rez-P{\'e}rez}, C. and {Rashkovetskyi}, M. and {Ravoux}, C. and {Rich}, J. and {Rocher}, A. and {Rockosi}, C. and {Rohlf}, J. and {Rom{\'a}n-Herrera}, J.~O. and {Ross}, A.~J. and {Rossi}, G. and {Ruggeri}, R. and {Ruhlmann-Kleider}, V. and {Samushia}, L. and {Sanchez}, E. and {Sanders}, N. and {Schlegel}, D. and {Schubnell}, M. and {Seo}, H. and {Shafieloo}, A. and {Sharples}, R. and {Silber}, J. and {Sinigaglia}, F. and {Sprayberry}, D. and {Tan}, T. and {Tarl{\'e}}, G. and {Taylor}, P. and {Turner}, W. and {Ure{\~n}a-L{\'o}pez}, L.~A. and {Vaisakh}, R. and {Valdes}, F. and {Valogiannis}, G. and {Vargas-Maga{\~n}a}, M. and {Verde}, L. and {Walther}, M. and {Weaver}, B.~A. and {Weinberg}, D.~H. and {White}, M. and {Wolfson}, M. and {Y{\`e}che}, C. and {Yu}, J. and {Zaborowski}, E.~A. and {Zarrouk}, P. and {Zhai}, Z. and {Zhang}, H. and {Zhao}, C. and {Zhao}, G.~B. and {Zhou}, R. and {Zou}, H. and {DESI Collaboration}},
        title = "{DESI DR2 results. II. Measurements of baryon acoustic oscillations and cosmological constraints}",
      journal = {\prd},
         year = 2025,
        month = oct,
       volume = {112},
       number = {8},
          eid = {083515},
        pages = {083515},
          doi = {10.1103/tr6y-kpc6},
archivePrefix = {arXiv},
       eprint = {2503.14738},
 primaryClass = {astro-ph.CO},
       adsurl = {https://ui.adsabs.harvard.edu/abs/2025PhRvD.112h3515A}
}

@ARTICLE{2023Uddin,
       author = {{Uddin}, Syed A. and {Burns}, Christopher R. and {Phillips}, Mark M. and {Suntzeff}, Nicholas B. and {Freedman}, Wendy L. and {Brown}, Peter J. and {Morrell}, Nidia and {Hamuy}, Mario and {Krisciunas}, Kevin and {Wang}, Lifan and et al.},
        title = "{Carnegie Supernova Project-I and -II: Measurements of $H_0$ using Cepheid, TRGB, and SBF Distance Calibration to Type Ia Supernovae}",
      journal = {arXiv e-prints},
         year = 2023,
        month = aug,
          eid = {arXiv:2308.01875},
        pages = {arXiv:2308.01875},
          doi = {10.48550/arXiv.2308.01875},
archivePrefix = {arXiv},
       eprint = {2308.01875},
 primaryClass = {astro-ph.CO},
       adsurl = {https://scixplorer.org/abs/2023arXiv230801875U}
}

@ARTICLE{roy26,
       author = {{Roy}, Arpita and {Feldman}, Stuart and {Klupar}, Pete and {DiPalma}, John and {Perlmutter}, Saul and {Douglas}, Ewan S. and {Aldering}, Greg and {Furesz}, Gabor and {Ingraham}, Patrick and {Stefansson}, Gudmundur and {Kelly}, Douglas and {Yang}, Fan Yang and {Wevers}, Thomas and {Arulanantham}, Nicole and {Lasker}, James and {Rigault}, Mickael and {Schlawin}, Everett and {Zandbergen}, Sander R. and {Worden}, S. Pete and {Anche}, Ramya and {Choi}, Heejoo and {Crossfield}, Ian J.~M. and {Derby}, Kevin and {Edelstein}, Jerry and {Eiklenborg}, Mike and {Gezari}, Suvi and {Giuliano}, Paul and {Hom}, Justin and {Hoyt}, Taylor J. and {Kang}, Hyukmo and {Kim}, Daewook and {Kunnumkai}, Keerthi and {Lacroix}, Leander and {Males}, Jared R. and {Maccarone}, Thomas J. and {Milani}, Kian and {Miller}, Timothy N. and {Miller}, Kelsey Lynn and {Nicolas}, Pierre and {Palmese}, Antonella and {Pero}, Jason and {Pueyo}, Laurent and {Rinaldi}, Stephanie and {Sand}, David J. and {Schneider}, Christian and {Sabhlok}, Sanchit and {Smith}, Arfon and {Stefan}, Irina I. and {Kalyani Subramanian}, Saraswathi and {Van Gorkom}, Kyle and {Wong}, Andre F. and {Yoo}, Jaegun and {Abdullah Al Zaman}, Md and {the Lazuli Science Team}},
        title = "{The Lazuli Space Observatory: Architecture \& Capabilities}",
      journal = {arXiv e-prints},
         year = 2026,
        month = jan,
          eid = {arXiv:2601.02556},
        pages = {arXiv:2601.02556},
          doi = {10.48550/arXiv.2601.02556},
archivePrefix = {arXiv},
       eprint = {2601.02556},
 primaryClass = {astro-ph.IM},
       adsurl = {https://ui.adsabs.harvard.edu/abs/2026arXiv260102556R}
}

@ARTICLE{childress14,
       author = {{Childress}, Michael J. and {Wolf}, Christian and {Zahid}, H. Jabran},
        title = "{Ages of Type Ia supernovae over cosmic time}",
      journal = {\mnras},
         year = 2014,
        month = dec,
       volume = {445},
       number = {2},
        pages = {1898-1911},
          doi = {10.1093/mnras/stu1892},
archivePrefix = {arXiv},
       eprint = {1409.2951},
 primaryClass = {astro-ph.CO},
       adsurl = {https://ui.adsabs.harvard.edu/abs/2014MNRAS.445.1898C}
}

@ARTICLE{Rigault20,
       author = {{Rigault}, M. and {Brinnel}, V. and {Aldering}, G. and {Antilogus}, P. and {Aragon}, C. and {Bailey}, S. and {Baltay}, C. and {Barbary}, K. and {Bongard}, S. and {Boone}, K. and {Buton}, C. and {Childress}, M. and {Chotard}, N. and {Copin}, Y. and {Dixon}, S. and {Fagrelius}, P. and {Feindt}, U. and {Fouchez}, D. and {Gangler}, E. and {Hayden}, B. and {Hillebrandt}, W. and {Howell}, D.~A. and {Kim}, A. and {Kowalski}, M. and {Kuesters}, D. and {Leget}, P.-F. and {Lombardo}, S. and {Lin}, Q. and {Nordin}, J. and {Pain}, R. and {Pecontal}, E. and {Pereira}, R. and {Perlmutter}, S. and {Rabinowitz}, D. and {Runge}, K. and {Rubin}, D. and {Saunders}, C. and {Smadja}, G. and {Sofiatti}, C. and {Suzuki}, N. and {Taubenberger}, S. and {Tao}, C. and {Thomas}, R.~C.},
        title = "{Strong dependence of Type Ia supernova standardization on the local specific star formation rate}",
      journal = {\aap},
         year = 2020,
        month = dec,
       volume = {644},
          eid = {A176},
        pages = {A176},
          doi = {10.1051/0004-6361/201730404},
archivePrefix = {arXiv},
       eprint = {1806.03849},
 primaryClass = {astro-ph.CO},
       adsurl = {https://ui.adsabs.harvard.edu/abs/2020A&A...644A.176R}
}

@ARTICLE{Bailey09,
       author = {{Bailey}, S. and {Aldering}, G. and {Antilogus}, P. and {Aragon}, C. and {Baltay}, C. and {Bongard}, S. and {Buton}, C. and {Childress}, M. and {Chotard}, N. and {Copin}, Y. and {Gangler}, E. and {Loken}, S. and {Nugent}, P. and {Pain}, R. and {Pecontal}, E. and {Pereira}, R. and {Perlmutter}, S. and {Rabinowitz}, D. and {Rigaudier}, G. and {Runge}, K. and {Scalzo}, R. and {Smadja}, G. and {Swift}, H. and {Tao}, C. and {Thomas}, R.~C. and {Wu}, C. and {Nearby Supernova Factory}},
        title = "{Using spectral flux ratios to standardize SN Ia luminosities}",
      journal = {\aap},
         year = 2009,
        month = jun,
       volume = {500},
       number = {2},
        pages = {L17-L20},
          doi = {10.1051/0004-6361/200911973},
archivePrefix = {arXiv},
       eprint = {0905.0340},
 primaryClass = {astro-ph.CO},
       adsurl = {https://ui.adsabs.harvard.edu/abs/2009A&A...500L..17B}
}

@software{Barbary16,
       author = {{Barbary}, Kyle and {Barclay}, Tom and {Biswas}, Rahul and {Craig}, Matt and {Feindt}, Ulrich and {Friesen}, Brian and {Goldstein}, Danny and {Jha}, Saurabh and {Rodney}, Steve and {Sofiatti}, Caroline and {Thomas}, Rollin C. and {Wood-Vasey}, Michael},
        title = "{SNCosmo: Python library for supernova cosmology}",
 howpublished = {Astrophysics Source Code Library, record ascl:1611.017},
         year = 2016,
        month = nov,
          eid = {ascl:1611.017},
archivePrefix = {ascl},
       eprint = {1611.017},
       adsurl = {https://ui.adsabs.harvard.edu/abs/2016ascl.soft11017B}
}

@software{Bushouse26,
       author = {{Bushouse}, Howard and {Eisenhamer}, Jonathan and {Dencheva}, Nadia and {Davies}, James and {Greenfield}, Perry and {Morrison}, Jane and {Hodge}, Phil and {Simon}, Bernie and {Grumm}, David and {Droettboom}, Michael and {Slavich}, Edward and {Sosey}, Megan and {Pauly}, Tyler and {Miller}, Todd and {Jedrzejewski}, Robert and {Hack}, Warren and {Davis}, David and {Crawford}, Steven and {Law}, David and {Gordon}, Karl and {Regan}, Michael and {Cara}, Mihai and {MacDonald}, Ken and {Bradley}, Larry and {Shanahan}, Clare and {Jamieson}, William and {Teodoro}, Mairan and {Williams}, Thomas and {Pena-Guerrero}, Maria and {Graham}, Brett and {Molter}, Edward and {Brandt}, Timothy and {Hayes}, Christian and {Cooper}, Rachel and {Clarke}, Melanie and {Filippazzo}, Joseph},
        title = "{JWST Calibration Pipeline}",
         year = 2026,
        month = may,
          eid = {10.5281/zenodo.20058613},
          doi = {10.5281/zenodo.20058613},
      version = {2.0.1},
    publisher = {Zenodo},
       adsurl = {https://ui.adsabs.harvard.edu/abs/2026zndo..20058613B}
}

@ARTICLE{Gelman92,
       author = {{Gelman}, Andrew and {Rubin}, Donald B.},
        title = "{Inference from Iterative Simulation Using Multiple Sequences}",
      journal = {Statistical Science},
         year = 1992,
        month = jan,
       volume = {7},
        pages = {457-472},
          doi = {10.1214/ss/1177011136},
       adsurl = {https://ui.adsabs.harvard.edu/abs/1992StaSc...7..457G}
}

@ARTICLE{Perlmutter98,
       author = {{Perlmutter}, S. and {Aldering}, G. and {della Valle}, M. and {Deustua}, S. and {Ellis}, R.~S. and {Fabbro}, S. and {Fruchter}, A. and {Goldhaber}, G. and {Groom}, D.~E. and {Hook}, I.~M. and {Kim}, A.~G. and {Kim}, M.~Y. and {Knop}, R.~A. and {Lidman}, C. and {McMahon}, R.~G. and {Nugent}, P. and {Pain}, R. and {Panagia}, N. and {Pennypacker}, C.~R. and {Ruiz-Lapuente}, P. and {Schaefer}, B. and {Walton}, N.},
        title = "{Discovery of a supernova explosion at half the age of the Universe}",
      journal = {\nat},
         year = 1998,
        month = jan,
       volume = {391},
       number = {6662},
        pages = {51-54},
          doi = {10.1038/34124},
archivePrefix = {arXiv},
       eprint = {astro-ph/9712212},
 primaryClass = {astro-ph},
       adsurl = {https://ui.adsabs.harvard.edu/abs/1998Natur.391...51P}
}

@ARTICLE{Coil2000,
       author = {{Coil}, Alison L. and {Matheson}, Thomas and {Filippenko}, Alexei V. and {Leonard}, Douglas C. and {Tonry}, John and {Riess}, Adam G. and {Challis}, Peter and {Clocchiatti}, Alejandro and {Garnavich}, Peter M. and {Hogan}, Craig J. and {Jha}, Saurabh and {Kirshner}, Robert P. and {Leibundgut}, B. and {Phillips}, M.~M. and {Schmidt}, Brian P. and {Schommer}, Robert A. and {Smith}, R. Chris and {Soderberg}, Alicia M. and {Spyromilio}, J. and {Stubbs}, Christopher and {Suntzeff}, Nicholas B. and {Woudt}, Patrick},
        title = "{Optical Spectra of Type IA Supernovae at Z=0.46 and Z=1.2}",
      journal = {\apjl},
         year = 2000,
        month = dec,
       volume = {544},
       number = {2},
        pages = {L111-L114},
          doi = {10.1086/317311},
archivePrefix = {arXiv},
       eprint = {astro-ph/0009102},
 primaryClass = {astro-ph},
       adsurl = {https://ui.adsabs.harvard.edu/abs/2000ApJ...544L.111C}
}

@ARTICLE{Mandel22,
       author = {{Mandel}, Kaisey S. and {Thorp}, Stephen and {Narayan}, Gautham and {Friedman}, Andrew S. and {Avelino}, Arturo},
        title = "{A hierarchical Bayesian SED model for Type Ia supernovae in the optical to near-infrared}",
      journal = {\mnras},
         year = 2022,
        month = mar,
       volume = {510},
       number = {3},
        pages = {3939-3966},
          doi = {10.1093/mnras/stab3496},
archivePrefix = {arXiv},
       eprint = {2008.07538},
 primaryClass = {astro-ph.CO},
       adsurl = {https://ui.adsabs.harvard.edu/abs/2022MNRAS.510.3939M}
}

@ARTICLE{Ward23,
       author = {{Ward}, Sam M. and {Thorp}, Stephen and {Mandel}, Kaisey S. and {Dhawan}, Suhail and {Jones}, David O. and {Taggart}, Kirsty and {Foley}, Ryan J. and {Narayan}, Gautham and {Chambers}, Kenneth C. and {Coulter}, David A. and {Davis}, Kyle W. and {de Boer}, Thomas and {de Soto}, Kaylee and {Earl}, Nicholas and {Gagliano}, Alex and {Gao}, Hua and {Hjorth}, Jens and {Huber}, Mark E. and {Izzo}, Luca and {Langeroodi}, Danial and {Magnier}, Eugene A. and {McGill}, Peter and {Rest}, Armin and {Rojas-Bravo}, C{\'e}sar and {Wojtak}, Rados{\l}aw and {Young Supernova Experiment}},
        title = "{Relative Intrinsic Scatter in Hierarchical Type Ia Supernova Sibling Analyses: Application to SNe 2021hpr, 1997bq, and 2008fv in NGC 3147}",
      journal = {\apj},
         year = 2023,
        month = oct,
       volume = {956},
       number = {2},
          eid = {111},
        pages = {111},
          doi = {10.3847/1538-4357/acf7bb},
archivePrefix = {arXiv},
       eprint = {2209.10558},
 primaryClass = {astro-ph.CO},
       adsurl = {https://ui.adsabs.harvard.edu/abs/2023ApJ...956..111W}
}

@ARTICLE{Grayling24,
       author = {{Grayling}, Matthew and {Thorp}, Stephen and {Mandel}, Kaisey S. and {Dhawan}, Suhail and {Uzsoy}, Ana Sofia M. and {Boyd}, Benjamin M. and {Hayes}, Erin E. and {Ward}, Sam M.},
        title = "{Scalable hierarchical BayeSN inference: investigating dependence of SN Ia host galaxy dust properties on stellar mass and redshift}",
      journal = {\mnras},
         year = 2024,
        month = jun,
       volume = {531},
       number = {1},
        pages = {953-976},
          doi = {10.1093/mnras/stae1202},
archivePrefix = {arXiv},
       eprint = {2401.08755},
 primaryClass = {astro-ph.CO},
       adsurl = {https://ui.adsabs.harvard.edu/abs/2024MNRAS.531..953G}
}

@ARTICLE{Pierel22,
       author = {{Pierel}, J.~D.~R. and {Jones}, D.~O. and {Kenworthy}, W.~D. and {Dai}, M. and {Kessler}, R. and {Ashall}, C. and {Do}, A. and {Peterson}, E.~R. and {Shappee}, B.~J. and {Siebert}, M.~R. and {Barna}, T. and {Brink}, T.~G. and {Burke}, J. and {Calamida}, A. and {Camacho-Neves}, Y. and {de Jaeger}, T. and {Filippenko}, A.~V. and {Foley}, R.~J. and {Galbany}, L. and {Fox}, O.~D. and {Gomez}, S. and {Hiramatsu}, D. and {Hounsell}, R. and {Howell}, D.~A. and {Jha}, S.~W. and {Kwok}, L.~A. and {P{\'e}rez-Fournon}, I. and {Poidevin}, F. and {Rest}, A. and {Rubin}, D. and {Scolnic}, D.~M. and {Shirley}, R. and {Strolger}, L.~G. and {Tinyanont}, S. and {Wang}, Q.},
        title = "{SALT3-NIR: Taking the Open-source Type Ia Supernova Model to Longer Wavelengths for Next-generation Cosmological Measurements}",
      journal = {\apj},
         year = 2022,
        month = nov,
       volume = {939},
       number = {1},
          eid = {11},
        pages = {11},
          doi = {10.3847/1538-4357/ac93f9},
archivePrefix = {arXiv},
       eprint = {2209.05594},
 primaryClass = {astro-ph.CO},
       adsurl = {https://ui.adsabs.harvard.edu/abs/2022ApJ...939...11P}
}

@ARTICLE{Arbour07,
       author = {{Arbour}, R. and {Li}, W. and {Mostardi}, R. and {Winslow}, D. and {Joubert}, N. and {Prasad}, R.},
        title = "{Supernovae 2007av-2007bd}",
      journal = {\iaucirc},
         year = 2007,
        month = apr,
       volume = {8829},
        pages = {2},
       adsurl = {https://ui.adsabs.harvard.edu/abs/2007IAUC.8829....2A}
}

@ARTICLE{2020Leget,
       author = {{L{\'e}get}, P.-F. and {Gangler}, E. and {Mondon}, F. and {Aldering}, G. and {Antilogus}, P. and {Aragon}, C. and {Bailey}, S. and {Baltay}, C. and {Barbary}, K. and {Bongard}, S. and {Boone}, K. and {Buton}, C. and {Chotard}, N. and {Copin}, Y. and {Dixon}, S. and {Fagrelius}, P. and {Feindt}, U. and {Fouchez}, D. and {Hayden}, B. and {Hillebrandt}, W. and {Kim}, A. and {Kowalski}, M. and {Kuesters}, D. and {Lombardo}, S. and {Lin}, Q. and {Nordin}, J. and {Pain}, R. and {Pecontal}, E. and {Pereira}, R. and {Perlmutter}, S. and {Ponder}, K.~A. and {Pruzhinskaya}, M.~V. and {Rabinowitz}, D. and {Rigault}, M. and {Runge}, K. and {Rubin}, D. and {Saunders}, C. and {Says}, L.-P. and {Smadja}, G. and {Sofiatti}, C. and {Suzuki}, N. and {Taubenberger}, S. and {Tao}, C. and {Thomas}, R.~C.},
        title = "{SUGAR: An improved empirical model of Type Ia supernovae based on spectral features}",
      journal = {\aap},
         year = 2020,
        month = apr,
       volume = {636},
          eid = {A46},
        pages = {A46},
          doi = {10.1051/0004-6361/201834954},
archivePrefix = {arXiv},
       eprint = {1909.11239},
 primaryClass = {astro-ph.CO},
       adsurl = {https://ui.adsabs.harvard.edu/abs/2020A&A...636A..46L}
}

@ARTICLE{2011Burns,
       author = {{Burns}, Christopher R. and {Stritzinger}, Maximilian and {Phillips}, M.~M. and {Kattner}, ShiAnne and {Persson}, S.~E. and {Madore}, Barry F. and {Freedman}, Wendy L. and {Boldt}, Luis and {Campillay}, Abdo and {Contreras}, Carlos and {Folatelli}, Gaston and {Gonzalez}, Sergio and {Krzeminski}, Wojtek and {Morrell}, Nidia and {Salgado}, Francisco and {Suntzeff}, Nicholas B.},
        title = "{The Carnegie Supernova Project: Light-curve Fitting with SNooPy}",
      journal = {\aj},
         year = 2011,
        month = jan,
       volume = {141},
       number = {1},
          eid = {19},
        pages = {19},
          doi = {10.1088/0004-6256/141/1/19},
archivePrefix = {arXiv},
       eprint = {1010.4040},
 primaryClass = {astro-ph.CO},
       adsurl = {https://ui.adsabs.harvard.edu/abs/2011AJ....141...19B}
}

@ARTICLE{2018Burns,
       author = {{Burns}, Christopher R. and {Parent}, Emilie and {Phillips}, M.~M. and {Stritzinger}, Maximilian and {Krisciunas}, Kevin and {Suntzeff}, Nicholas B. and {Hsiao}, Eric Y. and {Contreras}, Carlos and {Anais}, Jorge and {Boldt}, Luis and et al.},
        title = "{The Carnegie Supernova Project: Absolute Calibration and the Hubble Constant}",
      journal = {\apj},
         year = 2018,
        month = dec,
       volume = {869},
       number = {1},
          eid = {56},
        pages = {56},
          doi = {10.3847/1538-4357/aae51c},
archivePrefix = {arXiv},
       eprint = {1809.06381},
 primaryClass = {astro-ph.CO},
       adsurl = {https://scixplorer.org/abs/2018ApJ...869...56B}
}

@ARTICLE{2025Pierel,
       author = {{Pierel}, J.~D.~R. and {Coulter}, D.~A. and {Siebert}, M.~R. and {Akins}, H.~B. and {Engesser}, M. and {Fox}, O.~D. and {Franco}, M. and {Rest}, A. and {Agrawal}, A. and {Ajay}, Y. and {Allen}, N. and {Casey}, C.~M. and {DeCoursey}, C. and {Drakos}, N.~E. and {Egami}, E. and {Faisst}, A.~L. and {Gezari}, S. and {Gozaliasl}, G. and {Ilbert}, O. and {Jones}, D.~O. and {Karmen}, M. and {Kartaltepe}, J.~S. and {Koekemoer}, A.~M. and {Lane}, Z.~G. and {Larson}, R.~L. and {Li}, T. and {Liu}, D. and {Moriya}, T.~J. and {McCracken}, H.~J. and {Paquereau}, L. and {Quimby}, R.~M. and {Rich}, R.~M. and {Rhodes}, J. and {Robertson}, B.~E. and {Sanders}, D.~B. and {Shahbandeh}, M. and {Shuntov}, M. and {Silverman}, J.~D. and {Strolger}, L.~G. and {Toft}, S. and {Zenati}, Y.},
        title = "{Testing for Intrinsic Type Ia Supernova Luminosity Evolution at z > 2 with JWST}",
      journal = {\apjl},
         year = 2025,
        month = mar,
       volume = {981},
       number = {1},
          eid = {L9},
        pages = {L9},
          doi = {10.3847/2041-8213/adb1d9},
archivePrefix = {arXiv},
       eprint = {2411.11953},
 primaryClass = {astro-ph.CO},
       adsurl = {https://ui.adsabs.harvard.edu/abs/2025ApJ...981L...9P}
}

@ARTICLE{2024Pierel,
       author = {{Pierel}, J.~D.~R. and {Engesser}, M. and {Coulter}, D.~A. and {DeCoursey}, C. and {Siebert}, M.~R. and {Rest}, A. and {Egami}, E. and {Chen}, W. and {Fox}, O.~D. and {Jones}, D.~O. and {Joshi}, B.~A. and {Moriya}, T.~J. and {Zenati}, Y. and {Bunker}, A.~J. and {Cargile}, P.~A. and {Curti}, M. and {Eisenstein}, D.~J. and {Gezari}, S. and {Gomez}, S. and {Guolo}, M. and {Johnson}, B.~D. and {Karmen}, M. and {Maiolino}, R. and {Quimby}, R.~M. and {Robertson}, B. and {Shahbandeh}, M. and {Strolger}, L.~G. and {Sun}, F. and {Wang}, Q. and {Wevers}, T.},
        title = "{Discovery of an Apparent Red, High-velocity Type Ia Supernova at z = 2.9 with JWST}",
      journal = {\apjl},
         year = 2024,
        month = aug,
       volume = {971},
       number = {2},
          eid = {L32},
        pages = {L32},
          doi = {10.3847/2041-8213/ad6908},
archivePrefix = {arXiv},
       eprint = {2406.05089},
 primaryClass = {astro-ph.GA},
       adsurl = {https://ui.adsabs.harvard.edu/abs/2024ApJ...971L..32P}
}

@ARTICLE{1997Walton,
       author = {{\unskip Supernova Cosmology Project} and {Walton}, N. and {Ruiz-Lapuente}, P.},
        title = "{Supernovae}",
      journal = {\iaucirc},
         year = 1997,
        month = mar,
       volume = {6596},
        pages = {1},
       adsurl = {https://ui.adsabs.harvard.edu/abs/1997IAUC.6596....1W}
}

@ARTICLE{2023Rieke,
       author = {{Rieke}, Marcia J. and {Kelly}, Douglas M. and {Misselt}, Karl and {Stansberry}, John and {Boyer}, Martha and {Beatty}, Thomas and {Egami}, Eiichi and {Florian}, Michael and {Greene}, Thomas P. and {Hainline}, Kevin and {Leisenring}, Jarron and {Roellig}, Thomas and {Schlawin}, Everett and {Sun}, Fengwu and {Tinnin}, Lee and {Williams}, Christina C. and {Willmer}, Christopher N.~A. and {Wilson}, Debra and {Clark}, Charles R. and {Rohrbach}, Scott and {Brooks}, Brian and {Canipe}, Alicia and {Correnti}, Matteo and {DiFelice}, Audrey and {Gennaro}, Mario and {Girard}, Julien H. and {Hartig}, George and {Hilbert}, Bryan and {Koekemoer}, Anton M. and {Nikolov}, Nikolay K. and {Pirzkal}, Norbert and {Rest}, Armin and {Robberto}, Massimo and {Sunnquist}, Ben and {Telfer}, Randal and {Wu}, Chi Rai and {Ferry}, Malcolm and {Lewis}, Dan and {Baum}, Stefi and {Beichman}, Charles and {Doyon}, Ren{\'e} and {Dressler}, Alan and {Eisenstein}, Daniel J. and {Ferrarese}, Laura and {Hodapp}, Klaus and {Horner}, Scott and {Jaffe}, Daniel T. and {Johnstone}, Doug and {Krist}, John and {Martin}, Peter and {McCarthy}, Donald W. and {Meyer}, Michael and {Rieke}, George H. and {Trauger}, John and {Young}, Erick T.},
        title = "{Performance of NIRCam on JWST in Flight}",
      journal = {\pasp},
         year = 2023,
        month = feb,
       volume = {135},
       number = {1044},
          eid = {028001},
        pages = {028001},
          doi = {10.1088/1538-3873/acac53},
archivePrefix = {arXiv},
       eprint = {2212.12069},
 primaryClass = {astro-ph.IM},
       adsurl = {https://ui.adsabs.harvard.edu/abs/2023PASP..135b8001R}
}

@ARTICLE{2022Jakobsen,
       author = {{Jakobsen}, P. and {Ferruit}, P. and {Alves de Oliveira}, C. and {Arribas}, S. and {Bagnasco}, G. and {Barho}, R. and {Beck}, T.~L. and {Birkmann}, S. and {B{\"o}ker}, T. and {Bunker}, A.~J. and {Charlot}, S. and {de Jong}, P. and {de Marchi}, G. and {Ehrenwinkler}, R. and {Falcolini}, M. and {Fels}, R. and {Franx}, M. and {Franz}, D. and {Funke}, M. and {Giardino}, G. and {Gnata}, X. and {Holota}, W. and {Honnen}, K. and {Jensen}, P.~L. and {Jentsch}, M. and {Johnson}, T. and {Jollet}, D. and {Karl}, H. and {Kling}, G. and {K{\"o}hler}, J. and {Kolm}, M.-G. and {Kumari}, N. and {Lander}, M.~E. and {Lemke}, R. and {L{\'o}pez-Caniego}, M. and {L{\"u}tzgendorf}, N. and {Maiolino}, R. and {Manjavacas}, E. and {Marston}, A. and {Maschmann}, M. and {Maurer}, R. and {Messerschmidt}, B. and {Moseley}, S.~H. and {Mosner}, P. and {Mott}, D.~B. and {Muzerolle}, J. and {Pirzkal}, N. and {Pittet}, J.-F. and {Plitzke}, A. and {Posselt}, W. and {Rapp}, B. and {Rauscher}, B.~J. and {Rawle}, T. and {Rix}, H.-W. and {R{\"o}del}, A. and {Rumler}, P. and {Sabbi}, E. and {Salvignol}, J.-C. and {Schmid}, T. and {Sirianni}, M. and {Smith}, C. and {Strada}, P. and {te Plate}, M. and {Valenti}, J. and {Wettemann}, T. and {Wiehe}, T. and {Wiesmayer}, M. and {Willott}, C.~J. and {Wright}, R. and {Zeidler}, P. and {Zincke}, C.},
        title = "{The Near-Infrared Spectrograph (NIRSpec) on the James Webb Space Telescope. I. Overview of the instrument and its capabilities}",
      journal = {\aap},
         year = 2022,
        month = may,
       volume = {661},
          eid = {A80},
        pages = {A80},
          doi = {10.1051/0004-6361/202142663},
archivePrefix = {arXiv},
       eprint = {2202.03305},
 primaryClass = {astro-ph.IM},
       adsurl = {https://ui.adsabs.harvard.edu/abs/2022A&A...661A..80J}
}

@ARTICLE{2022Stein,
       author = {{Stein}, George and {Seljak}, Uro{\v{s}} and {B{\"o}hm}, Vanessa and {Aldering}, G. and {Antilogus}, P. and {Aragon}, C. and {Bailey}, S. and {Baltay}, C. and {Bongard}, S. and {Boone}, K. and {Buton}, C. and {Copin}, Y. and {Dixon}, S. and {Fouchez}, D. and {Gangler}, E. and {Gupta}, R. and {Hayden}, B. and {Hillebrandt}, W. and {Karmen}, M. and {Kim}, A.~G. and {Kowalski}, M. and {K{\"u}sters}, D. and {L{\'e}get}, P.-F. and {Mondon}, F. and {Nordin}, J. and {Pain}, R. and {Pecontal}, E. and {Pereira}, R. and {Perlmutter}, S. and {Ponder}, K.~A. and {Rabinowitz}, D. and {Rigault}, M. and {Rubin}, D. and {Runge}, K. and {Saunders}, C. and {Smadja}, G. and {Suzuki}, N. and {Tao}, C. and {Taubenberger}, S. and {Thomas}, R.~C. and {Vincenzi}, M. and {Nearby Supernova Factory}},
        title = "{A Probabilistic Autoencoder for Type Ia Supernova Spectral Time Series}",
      journal = {\apj},
         year = 2022,
        month = aug,
       volume = {935},
       number = {1},
          eid = {5},
        pages = {5},
          doi = {10.3847/1538-4357/ac7c08},
archivePrefix = {arXiv},
       eprint = {2207.07645},
 primaryClass = {astro-ph.CO},
       adsurl = {https://ui.adsabs.harvard.edu/abs/2022ApJ...935....5S}
}

@ARTICLE{2025Rubin,
       author = {{Rubin}, David and {Aldering}, Greg and {Fruchter}, Andy and {Galbany}, Lluis and {Hounsell}, Rebekah and {Kessler}, Rick and {Perlmutter}, Saul and {Rose}, Ben and {Sako}, Masao and {Scolnic}, Dan and {Truong}, Jannik and {the Roman Supernova Cosmology Project Infrastructure Team}},
        title = "{Fishing for the Optimal Roman High Latitude Time Domain Survey: Cosmological Constraints for 1,000 Possible Surveys}",
      journal = {arXiv e-prints},
         year = 2025,
        month = jun,
          eid = {arXiv:2506.04327},
        pages = {arXiv:2506.04327},
          doi = {10.48550/arXiv.2506.04327},
archivePrefix = {arXiv},
       eprint = {2506.04327},
 primaryClass = {astro-ph.CO},
       adsurl = {https://ui.adsabs.harvard.edu/abs/2025arXiv250604327R}
}

@ARTICLE{2010Kelly,
       author = {{Kelly}, Patrick L. and {Hicken}, Malcolm and {Burke}, David L. and {Mandel}, Kaisey S. and {Kirshner}, Robert P.},
        title = "{Hubble Residuals of Nearby Type Ia Supernovae are Correlated with Host Galaxy Masses}",
      journal = {\apj},
         year = 2010,
        month = jun,
       volume = {715},
       number = {2},
        pages = {743-756},
          doi = {10.1088/0004-637X/715/2/743},
archivePrefix = {arXiv},
       eprint = {0912.0929},
 primaryClass = {astro-ph.CO},
       adsurl = {https://ui.adsabs.harvard.edu/abs/2010ApJ...715..743K}
}
\bibliographystyle{aasjournalv7}

\end{document}